\documentclass[superscriptaddress,aps,twocolumn, showpacs,nofootinbib,longbibliography,notitlepage]{revtex4-2}
\usepackage{physics}
\usepackage{amsmath,amssymb,amsthm,amstext,mathrsfs}
\usepackage[colorlinks=true,citecolor=blue,urlcolor=blue]{hyperref}
\usepackage[pdftex]{graphicx}
\usepackage{times,txfonts}
\usepackage{braket}
\usepackage{color}
\usepackage{natbib}
\usepackage{amsmath,blkarray}
\usepackage{mathtools,mathrsfs}
\usepackage{latexsym}
\usepackage{tabularx, booktabs}
\usepackage{graphics,epstopdf}
\usepackage{graphicx}
\usepackage{graphicx}
\usepackage{amsfonts}
\usepackage{subcaption}
\usepackage{enumerate}
\usepackage{color,soul}
\usepackage{tikz}
\usetikzlibrary{arrows.meta, positioning}
\usetikzlibrary{shapes, positioning}

\newtheorem{proposition}{Proposition}

\newtheorem{thm}{Theorem}

\usepackage{comment}

\begin{document}

\title{Contextuality in sequential analogues of tripartite Bell scenarios}

\author{Som Kanjilal}
\affiliation{International Iberian Nanotechnology Laboratory, Av. Mestre José Veiga s/n, 4715-330 Braga, Portugal}
\email{somkanjilal@gmail.com}
\author{Lorenzo Catani}
\affiliation{International Iberian Nanotechnology Laboratory, Av. Mestre José Veiga s/n, 4715-330 Braga, Portugal}
\affiliation{INESC TEC, Rua da Universidade, 4710-057 Braga, Portugal}

\begin{abstract}
We extend to the tripartite setting the correspondence between Bell scenarios and sequential prepare-and-measure scenarios that is well understood in the bipartite case. Specifically, for each of the Mermin, no-signalling bilocal (NS$_2$), time-ordered bilocal (T$_2$), and Svetlichny notions of tripartite locality, we construct a corresponding sequential scenario and show that the locality condition translates into assumptions of generalized noncontextuality (preparation noncontextuality in all four cases, supplemented by transformation noncontextuality for Mermin and by measurement noncontextuality for NS$_2$). More precisely, the observed probabilities in the Bell and sequential scenarios admit analogous factorized decompositions in the respective ontological models. As a consequence, the corresponding tripartite nonlocality arguments can be reformulated as proofs of generalized contextuality. The correspondence is exact except for T$_2$, which requires the statistics to be reproducible for every time order of the parties, whereas a sequential scenario fixes the order in advance. Hence, not every T$_2$ inequality translates into a noncontextuality inequality. As an application, we construct a sequential prepare-and-measure game, a tripartite analogue of parity-oblivious multiplexing, whose winning probability is a linear function of the Bell expression in a T$_2$ inequality of Bancal \emph{et al.} [Phys.\ Rev.\ A \textbf{88}, 014102 (2013)]. The noncontextual and quantum bounds of the game correspond to the T$_2$-local and quantum bounds of this inequality, and we prove the quantum bound analytically.
\end{abstract}

\maketitle

\section{Introduction}

Bell scenarios are a paradigmatic setting for witnessing nonclassicality in quantum theory. In the standard bipartite case, Bell's theorem shows that the correlations predicted by quantum theory can fail to admit of a locally causal ontological model \cite{Bell1964}, thereby establishing a clear way in which quantum theory resists classical explanation. Beyond their foundational significance, Bell scenarios also play a central role in quantum information theory, especially in device-independent cryptography, randomness generation, and related tasks \cite{Brunner2014,Acin2007,Pironio2010,Brukner2004}.

A different but closely connected arena is provided by sequential prepare-and-measure scenarios. In such scenarios, a system is prepared according to a given input and subsequently subjected to one or more measurements in sequence~\cite{Mohan2019,Miklin2020,Anwer2021}. Among the most prominent information-processing tasks in this setting are random access codes~\cite{Ambainis1999}, where one aims to encode several bits of information into a more restricted physical carrier while still allowing partial retrieval of the encoded data. A particularly important constrained variant is parity-oblivious multiplexing, which is provably powered by preparation contextuality~\cite{Spekkens2009}. This is an instance of generalized contextuality~\cite{Spekkens2005}, a leading notion of nonclassicality that applies also to scenarios with single systems. An ontological model is noncontextual if it represents operationally equivalent preparations, transformations or measurements in the same way, and contextuality is the impossibility of such a model. In parity-oblivious multiplexing, the relevant operational equivalences are between mixtures of preparations, and are enforced by the parity-obliviousness constraint.

In the bipartite case, the relation between Bell scenarios and sequential contextuality scenarios is by now well understood. Operationally, one may regard one wing of a Bell experiment as remotely preparing ensembles for the other wing~\cite{TavakoliUola2020}; under the no-signalling constraint, distinct remote procedures that induce the same reduced statistics correspond to operationally equivalent preparations in the associated sequential experiment. In this way, bipartite Bell scenarios naturally give rise to prepare-and-measure scenarios (Fig.~\ref{fig:bipartite}) and, with the relevant operational equivalences taken into account, to generalized contextuality scenarios. Recent work has made this correspondence fully general by constructing an invertible map between arbitrary bipartite Bell scenarios and a family of contextuality scenarios, under which Bell-local behaviours correspond exactly to noncontextual ones~\cite{Wright2023}. Related connections have also been established for specific families of games, in particular between XOR nonlocal games and XOR$^{*}$ sequential games \cite{Henaut2018,CataniFaleiro2024}, between spatial and sequential random access codes~\cite{TavakoliMarques2016}, as well as between entanglement in a bipartite nonlocal scenario and generalized contextuality in the sequential scenario obtained from it by remote state preparation~\cite{Plavala2024}. Other links between nonlocality and contextuality are discussed in Refs.~\cite{Liang2011,Cabello2021}.

The tripartite case, however, is substantially more subtle. Already on the Bell side, there is no unique notion of locality beyond the fully local one, which underlies Mermin-type inequalities~\cite{Mermin1990} and requires the correlations among the three parties to be explained by a single shared ontic variable, with each party responding only to its own input. A violation of full locality may be due to nonlocal correlations between only two of the parties. It is sensible therefore to also consider weaker notions of locality, whose violation witnesses genuine tripartite nonlocality, that is, the presence of correlations that cannot be reproduced even if, in each run, two of the parties are allowed to share nonlocal resources. The first such notion is Svetlichny's hybrid local--nonlocal model~\cite{Svetlichny1987}, a convex mixture of terms in each of which two of the parties may share arbitrary correlations, while the third is local with respect to them. Later work showed that Svetlichny's formulation is too permissive from an operational perspective, since it also allows the two grouped parties to signal to each other, and motivated more restrictive definitions, introduced independently by Gallego \emph{et al.}~\cite{Gallego2012} and Bancal \emph{et al.}~\cite{Bancal2013}, namely the no-signalling bilocal (NS$_2$) and the time-ordered bilocal (T$_2$) models. In these models, the correlations within each grouped pair are required to be no-signalling and time-ordered, respectively, where time-ordered means that, for both time orderings of their measurements, they can be reproduced with signalling only from the earlier to the later of the two parties. Thus, unlike in the bipartite setting, the tripartite case involves several inequivalent locality assumptions, each requiring a different decomposition of the observed probabilities in terms of underlying ontic variables and each giving rise to its own family of Bell inequalities.

Although these notions of locality are standard in the study of multipartite nonlocality~\cite{Brunner2014}, the correspondence with sequential scenarios has not, to the best of our knowledge, been systematically extended to them. Such an extension requires identifying, for each notion, the associated sequential scenario, and showing how the corresponding locality assumption translates into assumptions of noncontextuality.
Part of the difficulty is visible already at the level of no-signalling. In the bipartite case, the time ordering of the sequential scenario and the operational equivalence among the preparations of the first party together reproduce every no-signalling condition of the Bell scenario (Sec.~\ref{Sec: Bipartite case}). In a tripartite chain, where the second party acts on the system before passing it on, they reproduce every no-signalling condition except the absence of signalling from the second party to the third. This last condition can only be imposed separately, as an operational equivalence concerning the second party, to which a further noncontextuality assumption then applies. Whether it has to be imposed, and in which form, depends on the notion of locality.

In this work, we establish such an extension for all four of these notions of locality, which define what we call the Mermin, NS$_2$, T$_2$, and Svetlichny scenarios (Fig.~\ref{fig:tripartite_bell}). For each of them, we construct a sequential counterpart, in which Alice prepares a system, Bob acts on it and passes it on, and Charlie measures it (Fig.~\ref{fig:tripartite_sequential}), and show that the relevant Bell locality assumption is translated into a noncontextuality assumption in the corresponding sequential setting. More precisely, in both descriptions the observed probabilities admit an analogous factorized decomposition in terms of response functions conditioned on an underlying ontic state. For NS$_2$, T$_2$ and Svetlichny, whose models are convex mixtures over the three bipartitions, this sequential scenario accounts for the term in which Alice is the lone party, and the full models correspond to convex mixtures of three sequential scenarios that differ in which party acts first. In the T$_2$ and Svetlichny cases, the only noncontextuality assumption is preparation noncontextuality with respect to an operational equivalence among Alice's preparations. In the Mermin case it is supplemented by transformation noncontextuality with respect to an operational equivalence satisfied by Bob's instrument, and in the NS$_2$ case by measurement noncontextuality with respect to a weaker operational equivalence, satisfied by Bob's instrument followed by Charlie's measurements (Table~\ref{tab:summary}). In this way, the relevant tripartite nonlocality arguments are turned into proofs of generalized contextuality, in the sense made precise at the end of Sec.~\ref{Sec:tripartite_sequential}. The correspondence is exact except for T$_2$, whose definition demands that the observed statistics be reproducible for every time order of the parties, whereas a sequential scenario fixes the order in advance. The sequential noncontextual models are therefore given by the T$_2$ term in which Bob and Charlie are grouped, with reproducibility demanded only for the order in which Bob acts before Charlie. They are strictly more general than the original term, and a T$_2$ inequality yields a noncontextuality inequality with the same bound if and only if the bound survives this relaxation (Sec.~\ref{Sec:tripartite_sequential}). As an application, we construct a sequential communication game, a tripartite analogue of parity-oblivious multiplexing, whose winning probability is a linear function of the Bell expression in a T$_2$ inequality of Bancal \emph{et al.}~\cite{Bancal2013} that satisfies this condition. The noncontextual and quantum bounds of the game correspond to the T$_2$-local and quantum bounds of this inequality. We prove the quantum bound analytically, in both the sequential and the Bell scenario, and give a qubit strategy that attains it. 

The remainder of the paper is structured as follows. In Sec.~\ref{Sec: Bipartite case} we recall the bipartite correspondence between Bell and sequential scenarios. Section~\ref{sec:tripartite} reviews the Mermin, NS$_2$, T$_2$ and Svetlichny Bell scenarios and constructs their sequential counterparts. Section~\ref{sec:pom_new} introduces the tripartite parity-oblivious multiplexing game, proves its noncontextual bound and gives the optimal quantum strategy, and Sec.~\ref{sec:conclusions} concludes.

\section{The bipartite case}
\label{Sec: Bipartite case}

In this section, we recall the structure of the correspondence between Bell and sequential prepare-and-measure scenarios in the bipartite case. This bipartite correspondence will serve as the template for the tripartite constructions developed in the following sections.

\subsection{Bell scenario}

Consider a standard bipartite Bell scenario involving two spatially separated parties, Alice and Bob. Alice receives an input $x \in X$ and produces an output $a \in A$, while Bob receives an input $y \in Y$ and produces an output $b \in B$, where $X,Y,A,B$ are finite sets. The operational data of the scenario are described by a conditional probability distribution
\(
    p(a,b|x,y),
\)
which specifies the joint probability of obtaining outputs $a$ and $b$ given measurement choices $x$ and $y$.

The \emph{no-signalling} condition requires that the marginal statistics observed by one party do not depend on the input chosen by the other party:
\begin{align}
    p(a|x,y)&=p(a|x,y') \qquad \forall\, a,x,y,y', \label{eq:ns_A}\\
    p(b|x,y)&=p(b|x',y) \qquad \forall\, b,x,x',y, \label{eq:ns_B}
\end{align}
where $p(a|x,y):=\sum_b p(a,b|x,y)$ and $p(b|x,y):=\sum_a p(a,b|x,y)$.
These conditions ensure that Alice's marginal distribution depends only on her own input, and Bob's marginal distribution depends only on his own input (we will also say that this is no-signalling in both directions, or \textit{two-way no-signalling}). One may therefore write
\begin{equation}
    p_A(a|x):=p(a|x,y),
    \qquad
    p_B(b|y):=p(b|x,y).
\end{equation}

A stronger requirement is that the observed correlations admit of a \emph{locally causal} ontological model. In Bell's framework, this means that there exists an underlying ontic variable $\lambda \in \Lambda$, distributed according to some probability distribution $\mu(\lambda)$ \cite{Bell1964}, such that the joint probabilities decompose as
\begin{equation}
    p(a,b|x,y)=\sum_{\lambda \in \Lambda} \mu(\lambda)\,
    \xi_A(a|x,\lambda)\,\xi_B(b|y,\lambda),
    \label{eq:bipartite-local}
\end{equation}
where $\xi_A(a|x,\lambda)$ and $\xi_B(b|y,\lambda)$ are response functions for Alice and Bob, respectively~\cite{Harrigan2010}. Equation \eqref{eq:bipartite-local} is the standard Bell locally causal factorization of the empirical probabilities.

As also evident in the causal diagram of Fig.~\ref{fig:bipartite}, this decomposition expresses the idea that, conditional on the ontic state $\lambda$, the outcome probabilities for Alice and Bob depend only on the local input at each wing. In particular, the dependence on the distant input is absent at the ontological level, and the joint distribution factorizes into a product of local response functions. It follows immediately that every locally causal model is no-signalling, although the converse is false.

\subsection{Sequential scenario}

We now recall how a bipartite Bell scenario gives rise to an associated sequential prepare-and-measure scenario, and that a no-signalling behaviour is Bell-local if and only if the associated sequential behaviour admits of a preparation-noncontextual model. The basic idea is to reinterpret one wing of the Bell experiment as remotely preparing ensembles for the other. We take Alice's wing as the preparation side and Bob's wing as the measurement side.

For each choice of input $x\in X$ and output $a\in A$ on Alice's side, one may define a preparation procedure $P_{a|x}$ for Bob's system. Operationally, this preparation is induced by Alice performing measurement $x$ and post-selecting on outcome $a$, which occurs with probability $p_A(a|x)$. Bob then receives an input $y\in Y$ and produces an output $b\in B$, so that the corresponding sequential statistics are described by
\begin{equation}
    p(b|P_{a|x},y):=\frac{p(a,b|x,y)}{p_A(a|x)},
    \label{eq:seqstat}
\end{equation}
whenever $p_A(a|x)>0$.

Unlike the Bell scenario, the sequential scenario is intrinsically time ordered. Hence Eq.~\eqref{eq:ns_A} is automatic, since Alice's earlier outcome cannot depend on Bob's later input. Equation~\eqref{eq:ns_B}, instead, becomes a condition on Alice's preparations. Ignoring Alice's outcome for a fixed input $x$ yields the mixture $\sum_a p_A(a|x)\,P_{a|x}$, on which, by Eq.~\eqref{eq:seqstat}, Bob's statistics are $\sum_a p_A(a|x)\,p(b|P_{a|x},y)=p(b|x,y)$. Equation~\eqref{eq:ns_B} states that these do not depend on $x$. This condition involves only Bob's inputs $y\in Y$. If it holds for every measurement that Bob could perform, as is the case in quantum theory, then for any two inputs $x,x'\in X$ the mixtures are operationally equivalent,
\begin{equation}
    \sum_a p_A(a|x)\, P_{a|x}
    \simeq
    \sum_a p_A(a|x')\, P_{a|x'},
    \label{eq:opeq}
\end{equation}
where $\simeq$ denotes operational equivalence. These are precisely the operational equivalences that allow the associated prepare-and-measure scenario to be treated as a generalized contextuality scenario~\cite{Spekkens2005}. In the basic bipartite case, they reduce to the familiar situation of distinct ensemble decompositions of the same mixed preparation, as in parity-oblivious multiplexing and related preparation-contextuality scenarios~\cite{Spekkens2009,Pusey2018,Hameedi2017,Saha2019,Khoshbin2024}.

A preparation-noncontextual ontological model for this sequential scenario consists of an ontic state space $\Lambda$, preparation distributions $\mu(\lambda|P_{a|x})$, and measurement response functions $\xi_B(b|y,\lambda)$ such that
\begin{equation}
    p(b|P_{a|x},y)
    =
    \sum_{\lambda\in\Lambda}
    \mu(\lambda|P_{a|x})\,\xi_B(b|y,\lambda),
    \label{eq:prepnc}
\end{equation}
and such that operationally equivalent preparation procedures are represented by the same ontic distribution. Since a mixture of preparations is represented by the corresponding mixture of ontic distributions, the operational equivalence~\eqref{eq:opeq} implies that
\begin{equation}
\begin{split}
    \mu(\lambda)&:=\sum_a p_A(a|x)\,\mu(\lambda|P_{a|x})\\
    &\;=\sum_a p_A(a|x')\,\mu(\lambda|P_{a|x'})
\end{split}
    \label{eq:prepnc2}
\end{equation}
for all $x,x'\in X$ and $\lambda\in\Lambda$.

\begin{figure}[t]
\centering
\includegraphics{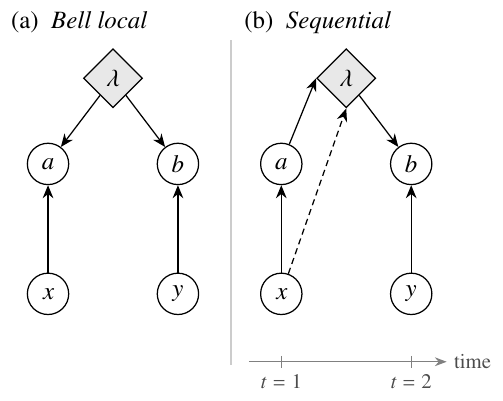}
\caption{Causal diagrams for the bipartite Bell scenario and the associated sequential prepare-and-measure scenario. Round nodes denote observable variables (inputs $x,y$; outputs $a,b$), diamond nodes denote ontic variables ($\lambda$), and arrows denote causal influence.
\textbf{(a)}~\emph{Bell local.} A single shared ontic variable $\lambda$ influences both outputs, and conditioned on $\lambda$ the two parties are locally independent [Eq.~\eqref{eq:bipartite-local}]. Time has no preferred direction.
\textbf{(b)}~\emph{Sequential.} Time flows left to right ($A$ at $t=1$, $B$ at $t=2$). Alice's input and output define the preparation $P_{a|x}$, which determines the distribution $\mu(\lambda|P_{a|x})$ of the ontic state $\lambda$ of the system sent to Bob, and Bob's output depends on $\lambda$ and on his input [Eq.~\eqref{eq:prepnc}]. The dashed arrow from $x$ to $\lambda$ is present also in a preparation-noncontextual model, since $\mu(\lambda|P_{a|x})$ may depend on $x$ for fixed $a$, but preparation noncontextuality requires this dependence to cancel once $a$ is averaged over [Eq.~\eqref{eq:prepnc2}]. The joint probabilities $p_A(a|x)\,p(b|P_{a|x},y)$ then take the same factorized form as in panel~(a), Eq.~\eqref{eq:bipartite-local} [via Eq.~\eqref{eq:xiAdef}].}
\label{fig:bipartite}
\end{figure}

We now prove the equivalence stated at the beginning of this subsection. First, if such a model exists, then $p(a,b|x,y)$ is Bell-local. Multiplying Eq.~\eqref{eq:prepnc} by $p_A(a|x)$ and using Eq.~\eqref{eq:seqstat} gives
\begin{equation}
    p(a,b|x,y)
    =
    \sum_{\lambda\in\Lambda}
    p_A(a|x)\,\mu(\lambda|P_{a|x})\,\xi_B(b|y,\lambda).
    \label{eq:jointfromseq}
\end{equation}
Define
\begin{equation}
    \xi_A(a|x,\lambda):=\frac{p_A(a|x)\,\mu(\lambda|P_{a|x})}{\mu(\lambda)}
    \label{eq:xiAdef}
\end{equation}
whenever $\mu(\lambda)>0$ (when $\mu(\lambda)=0$, the corresponding terms of Eq.~\eqref{eq:jointfromseq} vanish). By Eq.~\eqref{eq:prepnc2}, $\sum_a\xi_A(a|x,\lambda)=1$ for every $x$, so $\xi_A$ is a valid response function for Alice, and substituting Eq.~\eqref{eq:xiAdef} into Eq.~\eqref{eq:jointfromseq} gives the Bell-local decomposition~\eqref{eq:bipartite-local}. Equation~\eqref{eq:xiAdef} is a Bayesian inversion. It rewrites the joint distribution $p_A(a|x)\,\mu(\lambda|P_{a|x})$ of $a$ and $\lambda$ as a distribution over $\lambda$ followed by a response function from $\lambda$ to $a$. This rewriting is possible in any ontological model, but in general the resulting distribution $\sum_a p_A(a|x)\,\mu(\lambda|P_{a|x})$ over $\lambda$ depends on $x$. Preparation noncontextuality is precisely what removes this dependence. It does not remove the dependence of $\mu(\lambda|P_{a|x})$ on $x$ at fixed $a$, which is why the arrow from $x$ to $\lambda$ remains in Fig.~\ref{fig:bipartite}(b), where it is dashed.

Conversely, given a Bell-local model~\eqref{eq:bipartite-local}, setting $\mu(\lambda|P_{a|x}):=\mu(\lambda)\,\xi_A(a|x,\lambda)/p_A(a|x)$ yields a model of the form~\eqref{eq:prepnc} that satisfies Eq.~\eqref{eq:prepnc2}, i.e.\ that is preparation noncontextual with respect to the operational equivalences~\eqref{eq:opeq}~\cite{Wright2023}. In this sense, the bipartite Bell and sequential descriptions are two operational presentations of the same underlying factorization structure. Figure~\ref{fig:bipartite} shows the causal structures of a local model of the Bell scenario and of a noncontextual model of the sequential scenario.

\section{The tripartite case}
\label{sec:tripartite}

We now turn to the tripartite setting, which is the main focus of this work. We first review four tripartite Bell scenarios and their associated locality assumptions, then translate each into a sequential prepare-and-measure scenario with a corresponding noncontextuality assumption.

\subsection{Bell scenarios}
\label{sec:tripartite_bell}

Consider a tripartite Bell scenario involving three spatially separated parties, Alice, Bob, and Charlie. Alice receives an input $x\in X$ and produces an output $a\in A$, Bob receives an input $y\in Y$ and produces an output $b\in B$, and Charlie receives an input $z\in Z$ and produces an output $c\in C$, where $X,Y,Z,A,B,C$ are finite sets. The operational data of the scenario are described by a conditional probability distribution $p(a,b,c|x,y,z)$, which specifies the joint probability of outputs $a,b,c$ given the measurement choices $x,y,z$.

As in the bipartite case, we assume that the observed statistics satisfy the no-signalling constraints between spatially separated parties. We present four tripartite Bell scenarios, the Mermin, NS$_2$, T$_2$, and Svetlichny ones, in order of decreasing strength of the locality notion they define, so that each relaxes the locality assumption of the previous one. Their causal diagrams are shown in Fig.~\ref{fig:tripartite_bell}.

\subsubsection{Mermin scenario}

The causal diagram of a fully local, or Mermin, scenario is represented in Fig.~\ref{fig:tripartite_bell}(a). A Mermin-local ontological model~\cite{Mermin1990} prescribes an ontic state space $\Lambda$, a probability distribution $\mu(\lambda)$ over $\Lambda$, and local response functions for the three parties such that
\begin{equation}
    p_{\mathrm{M}}(a,b,c|x,y,z)
    =
    \sum_{\lambda\in\Lambda}
    \mu(\lambda)\,
    \xi_A(a|x,\lambda)\,
    \xi_B(b|y,\lambda)\,
    \xi_C(c|z,\lambda).
    \label{eq:mermin-local}
\end{equation}
Conditioned on $\lambda$, each party responds only to its own local input, and the joint probability
factorizes completely.

\subsubsection{NS$_2$ scenario}

In the NS$_2$ scenario, the observed distribution is assumed to be a convex mixture of terms, each of which is local with respect to one bipartition, with the correlations within each grouped pair required to be no-signalling for every value of the ontic variable. The resulting NS$_2$ ontological model~\cite{Gallego2012,Bancal2013} prescribes correlations of the form
\begin{align}
    & p_{\mathrm{NS}_2}(a,b,c|x,y,z)
    =\nonumber\\
    &\sum_{\lambda_{AB}}
    \mu_{AB|C}(\lambda_{AB})\,
    \xi^{\mathrm{NS}}_{AB}(a,b|x,y,\lambda_{AB})\,
    \xi_C(c|z,\lambda_{AB})
    \nonumber\\
    &+\;\sum_{\lambda_{AC}}
    \mu_{AC|B}(\lambda_{AC})\,
    \xi^{\mathrm{NS}}_{AC}(a,c|x,z,\lambda_{AC})\,
    \xi_B(b|y,\lambda_{AC})
    \nonumber\\
    &+\;\sum_{\lambda_{BC}}
    \mu_{BC|A}(\lambda_{BC})\,
    \xi^{\mathrm{NS}}_{BC}(b,c|y,z,\lambda_{BC})\,
    \xi_A(a|x,\lambda_{BC}),
    \label{eq:ns2}
\end{align}
where $\sum_{\lambda_{AB}} \mu_{AB|C}(\lambda_{AB}) + \sum_{\lambda_{AC}} \mu_{AC|B}(\lambda_{AC}) +
\sum_{\lambda_{BC}} \mu_{BC|A}(\lambda_{BC}) = 1$. The subscript $AB|C$ is a label identifying the bipartition (parties $A,B$ grouped, party $C$ lone); it is \textit{not} a conditional. Each grouped-pair response function is a no-signalling box. For the $BC$ pair, this means that
\begin{align}
    \sum_c\xi^{\mathrm{NS}}_{BC}(b,c|y,z,\lambda_{BC})&=\sum_c\xi^{\mathrm{NS}}_{BC}(b,c|y,z',\lambda_{BC}),\nonumber\\
    \sum_b\xi^{\mathrm{NS}}_{BC}(b,c|y,z,\lambda_{BC})&=\sum_b\xi^{\mathrm{NS}}_{BC}(b,c|y',z,\lambda_{BC})
    \label{eq:ns_box}
\end{align}
for all $b,c,y,y',z,z'$ and every $\lambda_{BC}$, and analogously for the other pairs. The grouped pair may thus share nonlocal correlations, but its ontic states cannot signal in either direction. This model cannot be represented by a single directed acyclic graph; it requires a convex mixture over three distinct causal structures, one for each bipartition. The causal diagram of the $BC|A$ term is that of Fig.~\ref{fig:tripartite_bell}(c), with the box constrained to be no-signalling for every value of $\lambda_{BC}$.

\subsubsection{T$_2$ scenario}

The T$_2$ scenario has the same convex-mixture-over-bipartitions structure as the NS$_2$ scenario, with the bipartite correlations within each grouped pair constrained to be time-ordered rather than no-signalling. The resulting T$_2$ ontological model~\cite{Gallego2012,Bancal2013} prescribes correlations of the form
\begin{align}
    & p_{T_2}(a,b,c|x,y,z)
    =\nonumber\\
    &\sum_{\lambda_{AB}}
    \mu_{AB|C}(\lambda_{AB})\,
    \xi^{T_{AB}}(a,b|x,y,\lambda_{AB})\,
    \xi_C(c|z,\lambda_{AB})
    \nonumber\\
    &+\;\sum_{\lambda_{AC}}
    \mu_{AC|B}(\lambda_{AC})\,
    \xi^{T_{AC}}(a,c|x,z,\lambda_{AC})\,
    \xi_B(b|y,\lambda_{AC})
    \nonumber\\
    &+\;\sum_{\lambda_{BC}}
    \mu_{BC|A}(\lambda_{BC})\,
    \xi^{T_{BC}}(b,c|y,z,\lambda_{BC})\,
    \xi_A(a|x,\lambda_{BC}),
    \label{eq:t2}
\end{align}
with the weights normalized as in Eq.~\eqref{eq:ns2}. Here $T_{AB}$ denotes the time ordering of Alice's and Bob's measurements, either $A<B$ (Alice measures first) or $B<A$ (Bob measures first), and $\xi^{T_{AB}}(a,b|x,y,\lambda_{AB})$ is the corresponding bipartite response function, $\xi^{A<B}(a,b|x,y,\lambda_{AB}) = \xi_A(a|x,\lambda_{AB})\, \xi_B(b|y,a,x,\lambda_{AB})$ or $\xi^{B<A}(a,b|x,y,\lambda_{AB}) = \xi_B(b|y,\lambda_{AB})\,\xi_A(a|x,b,y,\lambda_{AB})$, respectively. In either case it is at most one-way signalling, from the earlier to the later party. The  functions $\xi^{T_{AC}}(a,c|x,z,\lambda_{AC})$ and $\xi^{T_{BC}}(b,c|y,z,\lambda_{BC})$ are defined analogously. Crucially, the time ordering of the measurements is not fixed in advance, and the decomposition~\eqref{eq:t2} must reproduce $p_{T_2}$ for every time ordering, with the same weights and the same response functions of the lone parties. In other words, the grouped-pair response functions may depend on the ordering, but the observed statistics must not~\cite{Bancal2013}. As a consequence, each term of Eq.~\eqref{eq:t2}, once averaged over its ontic variable, is no-signalling, even though individual ontic states may signal one way. A no-signalling box can be decomposed in either time ordering, for instance as $\xi^{\mathrm{NS}}_{BC}(b,c|y,z,\lambda_{BC})=\xi_B(b|y,\lambda_{BC})\,\xi_C(c|z,b,y,\lambda_{BC})$, with $\xi_B(b|y,\lambda_{BC}):=\sum_c\xi^{\mathrm{NS}}_{BC}(b,c|y,z,\lambda_{BC})$, for the ordering $B<C$, and symmetrically for $C<B$. Every NS$_2$ model is therefore a T$_2$ model with the same weights and the same response functions of the lone parties, and the inclusion is strict~\cite{Gallego2012,Bancal2013}. The causal diagram of the T$_2$ model is represented in Fig.~\ref{fig:tripartite_bell}(b).

\subsubsection{Svetlichny scenario}

\begin{figure*}[t]
\centering
\includegraphics{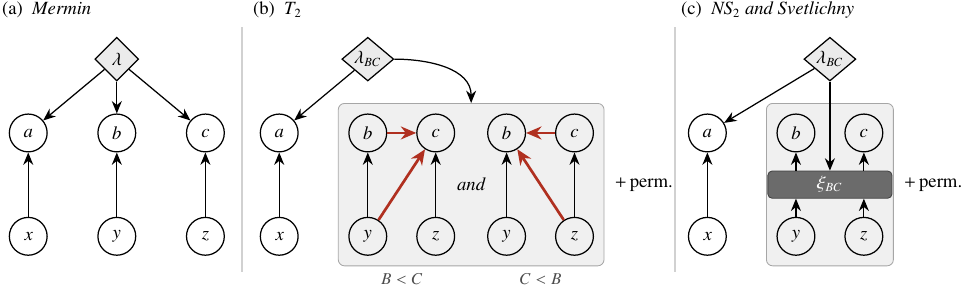}
\caption{Causal diagrams for the four tripartite Bell scenarios. The Mermin, T$_2$, and Svetlichny scenarios of panels~(a)--(c) are ordered by decreasing strength of the locality notion they define, and the NS$_2$ scenario, which lies between the Mermin and T$_2$ ones, shares panel~(c) with the Svetlichny one. Round nodes denote observable variables (inputs $x,y,z$; outputs $a,b,c$), diamond nodes denote ontic variables, and arrows denote causal influence. An arrow entering a shaded box acts on every output inside it. Time has no preferred direction in a Bell scenario.
\textbf{(a)}~\emph{Mermin.} A single shared ontic variable $\lambda$ influences all three parties, which, conditioned on $\lambda$, are locally independent [Eq.~\eqref{eq:mermin-local}].
\textbf{(b)}~\emph{T$_2$.} The $BC|A$ term of Eq.~\eqref{eq:t2}. The ontic variable $\lambda_{BC}$ is shared by the lone party $A$ and the grouped pair $BC$ (shaded box), with no influence between the box and $A$. Within the pair the correlations are time-ordered. Response functions are specified for both orderings, $B<C$ and $C<B$ (indicated by ``and''), the one that applies being fixed by which party actually measures first. In each, the output of the later party may depend on both the input and the output of the earlier one (red arrows), and $\lambda_{BC}$ enters both. The weights and the response function of the lone party are the same for both orderings, and both must reproduce the same observed statistics~\cite{Bancal2013}. Requiring a decomposition for only one ordering would yield a strictly weaker notion of locality. The $AB|C$ and $AC|B$ terms are obtained by permutation, and the model is a convex mixture of the three terms.
\textbf{(c)}~\emph{NS$_2$ and Svetlichny.} The $BC|A$ term of Eq.~\eqref{eq:ns2} or of Eq.~\eqref{eq:svetlichny}. As in~(b), but both inputs and $\lambda_{BC}$ enter a single response function $\xi_{BC}$ (dark box), which produces both outputs. This response function, denoted $\xi^{\mathrm{NS}}_{BC}$ in Eq.~\eqref{eq:ns2}, is no-signalling for every value of $\lambda_{BC}$ in the NS$_2$ scenario [Eq.~\eqref{eq:ns_box}], and entirely unconstrained in the Svetlichny one. The other terms are obtained by permutation.}
\label{fig:tripartite_bell}
\end{figure*}

The last scenario we consider, the Svetlichny scenario, is the original proposal for capturing the absence of genuine tripartite nonlocality~\cite{Svetlichny1987}. It has the same convex-mixture-over-bipartitions structure as the T$_2$ scenario, but the bipartite correlations within each grouped pair are left entirely unconstrained, so that it defines a strictly weaker notion of locality. The resulting Svetlichny ontological model prescribes correlations of the form
\begin{align}
    & p_{\mathrm{S}}(a,b,c|x,y,z)
    =\nonumber\\
    &\sum_{\lambda_{AB}}
    \mu_{AB|C}(\lambda_{AB})\,
    \xi_{AB}(a,b|x,y,\lambda_{AB})\,
    \xi_C(c|z,\lambda_{AB})
    \nonumber\\
    &+\;\sum_{\lambda_{AC}}
    \mu_{AC|B}(\lambda_{AC})\,
    \xi_{AC}(a,c|x,z,\lambda_{AC})\,
    \xi_B(b|y,\lambda_{AC})
    \nonumber\\
    &+\;\sum_{\lambda_{BC}}
    \mu_{BC|A}(\lambda_{BC})\,
    \xi_{BC}(b,c|y,z,\lambda_{BC})\,
    \xi_A(a|x,\lambda_{BC}),
    \label{eq:svetlichny}
\end{align}
with the weights normalized as in Eq.~\eqref{eq:ns2}. Here the grouped-pair response functions $\xi_{AB},\xi_{AC},\xi_{BC}$ are unrestricted, whereas in Eq.~\eqref{eq:t2} they are time-ordered. It has been argued that Svetlichny's notion of locality is not operationally well-motivated, since its signalling ontic states can lead to grandfather-type paradoxes~\cite{Bancal2013}, and since it is inconsistent with the principle that genuine tripartite nonlocality cannot be created by wirings and classical communication prior to the inputs~\cite{Gallego2012}. These are the shortcomings that the NS$_2$ and T$_2$ refinements above are designed to remedy. The causal diagram of the Svetlichny model is represented in Fig.~\ref{fig:tripartite_bell}(c).

\subsection{Sequential scenarios}
\label{Sec:tripartite_sequential}

We now construct sequential scenarios associated with the tripartite Bell scenarios of the previous subsection. The four sequential scenarios are variations on a common one, and we treat them in the order Mermin, NS$_2$, T$_2$, Svetlichny, as in Sec.~\ref{sec:tripartite_bell}.

\subsubsection*{The common sequential scenario}

The common scenario is the time-ordered process in which Alice acts first, Bob second, and Charlie third. Alice receives an input $x$ and produces an output $a$; this is operationally described by the preparation procedure $P_{a|x}$ of the system passed to Bob. Bob receives an input $y$ and applies an instrument to the system, obtaining an output $b$ and passing the system on to Charlie. We denote by $T_{b|y}$ the transformation that Bob's instrument applies when the outcome is $b$, and by $P_{ab|xy}$ the resulting preparation procedure of the system that Charlie receives, i.e.\ $P_{a|x}$ followed by $T_{b|y}$ and post-selected on $b$. Charlie finally receives an input $z$ and produces an output $c$. With a transformation between the preparation and the final measurement, this is a prepare--transform--measure scenario~\cite{Mohan2019,SchmidPTM2026}.
Because the scenario is time ordered, the only causal structure available is $A \to B \to C$, and the observed statistics take the form
\begin{equation}
\label{eq:seq_markov}
p(a,b,c|x,y,z) = p_{A}(a|x)\,p_{B}(b|P_{a|x},y)\,p_{C}(c|P_{ab|xy},z),
\end{equation}
which expresses that each party's outcome depends only on its own input and on the preparation it receives. In particular, Eq.~\eqref{eq:seq_markov} implies that Alice's outcome cannot depend on Bob's or Charlie's inputs, and Bob's outcome cannot depend on Charlie's input, i.e.\ there is no signalling from a later party to an earlier one.

One operational equivalence is common to all four cases. It concerns Alice's preparations and states that, for any two inputs $x,x'$,
\begin{equation}
\label{eq:opeqA}
\sum_a p_A(a|x)\,P_{a|x} \;\simeq\; \sum_a p_A(a|x')\,P_{a|x'},
\end{equation}
where the equivalence is with respect to every instrument of Bob followed by every measurement of Charlie. This is the direct tripartite analogue of the bipartite operational equivalence~\eqref{eq:opeq}. Under Eq.~\eqref{eq:opeqA}, the statistics satisfy the no-signalling relation from Alice,
\begin{align}
\label{eq:nosigA2BC}
\sum_a p(a,b,c|x,y,z) &= \sum_a p(a,b,c|x',y,z),
\end{align}
i.e.\ the joint statistics of Bob and Charlie are independent of Alice's input once her output is coarse-grained over.

The four cases differ in what is assumed about Bob's stage. In the Mermin case, Bob's instrument satisfies an operational equivalence of its own, in that his outcome-averaged transformation does not depend on his input [Eq.~\eqref{eq:mermin_obliv} below]. In the NS$_2$ case the condition on Bob is weaker, in that only the statistics of Charlie's measurements, with Bob's outcome ignored, must not depend on Bob's input [Eq.~\eqref{eq:ns2_obliv} below]. In the T$_2$ case nothing is assumed about Bob's instrument, and the $BC$ pair is treated as a single measurement wing that is internally time-ordered. In the Svetlichny case Bob and Charlie act as a single receiver.

In an ontological model of the common scenario, Alice's preparation $P_{a|x}$ is represented by a distribution $\mu(\lambda|P_{a|x})$ over the ontic states $\lambda$ of the system she sends, Bob's instrument by a stochastic map $\tau(\lambda',b|\lambda,y)$, and Charlie's measurement by a response function $\xi_C(c|z,\lambda')$. Here $\tau(\lambda',b|\lambda,y)$ is the probability that, for input $y$ and a system in the ontic state $\lambda$, Bob obtains the outcome $b$ and passes on a system in the ontic state $\lambda'$, so that $\sum_{\lambda',b}\tau(\lambda',b|\lambda,y)=1$. The observed statistics~\eqref{eq:seq_markov} are then represented as
\begin{align}
\label{tripartiteontic}
p&(a,b,c|x,y,z) = \nonumber\\
&\sum_{\lambda,\lambda'}
p_{A}(a|x)\,
\mu(\lambda|P_{a|x})\,
\tau(\lambda',b|\lambda,y)\,
\xi_{C}(c|z,\lambda').
\end{align}
Equation~\eqref{tripartiteontic}, while \emph{not} assuming noncontextuality, assumes that the time ordering $A\to B\to C$ holds at the ontological level. Bob's map $\tau$ does not depend on Charlie's later input $z$, and Charlie's response depends on Alice's and Bob's inputs and outputs only through the ontic state $\lambda'$ of the system he receives. 

Moreover, Bob's map depends on Alice's input and output only through the ontic state $\lambda$ of the system he receives, and Bob's and Charlie's inputs are chosen independently of the ontic states, so that $\mu(\lambda|P_{a|x})$ does not depend on $y$ and $z$. Finally, $\lambda$ and $\lambda'$ are the complete ontic states of the systems that are passed on, and any classical memory that the parties share before receiving their inputs is regarded as part of these systems. Accordingly, the operational equivalence~\eqref{eq:opeqA}, and those that we impose on Bob's stage in Secs.~\ref{sec:seq_mermin} and~\ref{sec:seq_ns2}, are understood with respect to procedures that may access such memory. Otherwise they would have no force. For instance, if Alice and Charlie shared a uniformly random bit $r$ and Alice sent a system encoding $x\oplus r$, the system alone would satisfy Eq.~\eqref{eq:opeqA}, while Charlie, who knows $r$, would learn $x$.

\begin{figure*}[t]
\centering
\includegraphics{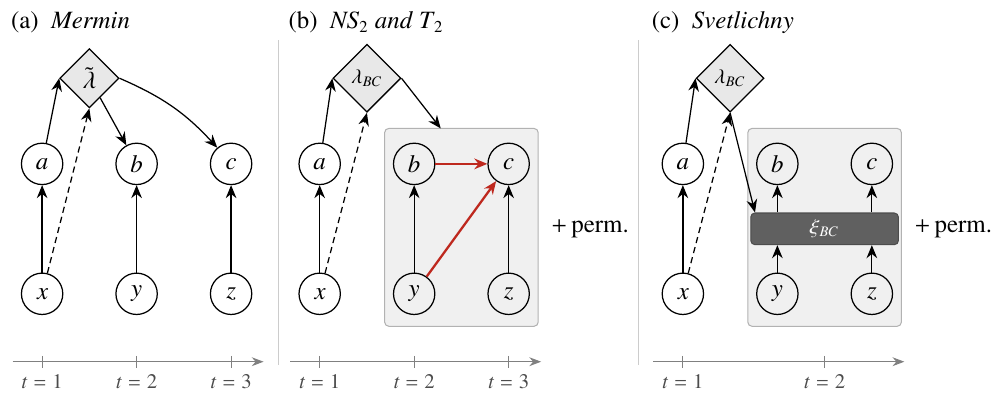}
\caption{Causal diagrams of the noncontextual ontological models for the sequential versions of the four scenarios of Fig.~\ref{fig:tripartite_bell}, drawn in prepare-and-measure order as in Fig.~\ref{fig:bipartite}(b). Conventions as in Fig.~\ref{fig:tripartite_bell}. Time flows left to right ($A$ at $t=1$, and in (a) and (b) $B$ at $t=2$ and $C$ at $t=3$). In every panel, Alice's input and output define the preparation $P_{a|x}$, which determines the distribution of the ontic state of the system that Alice sends. The dashed arrow from $x$ to this ontic variable is as in Fig.~\ref{fig:bipartite}(b), with Eq.~\eqref{eq:opeqA} in place of Eq.~\eqref{eq:opeq}. In the noncontextual model, the joint probabilities $p(a,b,c|x,y,z)$ take the factorized form of the corresponding scenario of Fig.~\ref{fig:tripartite_bell}, for T$_2$ only for the ordering $B<C$.
\textbf{(a)}~\emph{Mermin sequential.} The model of Eq.~\eqref{eq:mermin_step1b}, where $\tilde\lambda=(\lambda,\lambda')$ is the pair of the ontic states received by Bob and by Charlie. Transformation noncontextuality applied to Bob's equivalence~\eqref{eq:mermin_obliv} makes the distribution of $\lambda'$ given $\lambda$ independent of Bob's input, and the Bayesian inversion of Bob's stage [Eq.~\eqref{eq:xi_bob_mermin}] turns Bob's output into a response to $\tilde\lambda$, so there is no arrow from Bob to Charlie. The inversion of Alice's stage then gives the joint probabilities the same factorized form as in Fig.~\ref{fig:tripartite_bell}(a) [Eq.~\eqref{eq:mermin_final}].
\textbf{(b)}~\emph{NS$_2$ and T$_2$ sequential.} The model of Eqs.~\eqref{eq:svet_ontic} and~\eqref{eq:t2_ordered}. The $BC$ pair is a single grouped unit sharing the ontic variable $\lambda_{BC}$ of the system sent by Alice, internally a time-ordered $B\to C$ process. Charlie's output depends on Bob's input and output $(y,b)$ through the system that Bob passes on (red arrows), the one-way signalling permitted in the $B<C$ ordering. In the T$_2$ case, the inversion of Alice's stage gives the joint probabilities the form of Eq.~\eqref{eq:t2_final}, which is that of the $BC|A$ term of Fig.~\ref{fig:tripartite_bell}(b) for the ordering $B<C$ only. Since the sequential scenario fixes this ordering in advance, this form admits strictly more joint probabilities than the $BC|A$ term of T$_2$. In the NS$_2$ case, Charlie's response, averaged over Bob's output, is in addition independent of Bob's input for every value of $\lambda_{BC}$ [Eq.~\eqref{eq:mnc_bob}], and the inversion gives exactly the $BC|A$ term of Eq.~\eqref{eq:ns2}. The other bipartitions correspond to the sequential scenarios in which Bob or Charlie is the lone preparation party.
\textbf{(c)}~\emph{Svetlichny sequential.} The model of Eq.~\eqref{eq:svet_ontic} with $\xi_{BC}$ unconstrained. Bob and Charlie act as a single receiver at $t=2$, which obtains both inputs before producing both outputs, so that both inputs and $\lambda_{BC}$ enter a single response function $\xi_{BC}$ (dark box). The inversion of Alice's stage gives the joint probabilities the form of Eq.~\eqref{eq:svet_summand}, which is that of the Svetlichny $BC|A$ term of Fig.~\ref{fig:tripartite_bell}(c), and convex mixtures over the three choices of preparing party give the form of the full Svetlichny decomposition.}
\label{fig:tripartite_sequential}
\end{figure*}

In all four cases we apply preparation noncontextuality to Alice's equivalence~\eqref{eq:opeqA}, exactly as in Eqs.~\eqref{eq:prepnc} and~\eqref{eq:prepnc2} of the bipartite case; this is what allows the Bayesian inversion of Alice's stage. In the Mermin and NS$_2$ cases we apply, in addition, transformation and measurement noncontextuality, respectively, to the condition on Bob (Secs.~\ref{sec:seq_mermin} and~\ref{sec:seq_ns2}). The noncontextual ontological model of each case is shown in Fig.~\ref{fig:tripartite_sequential}.

\subsubsection*{Reduction to a bipartite scenario}

The Bayesian inversion of Alice's stage can be carried out once for all cases. In the common model~\eqref{tripartiteontic}, Bob's and Charlie's stages can be grouped into the joint response function
\begin{equation}
\label{eq:xi_BC_def}
\xi_{BC}(b,c|y,z,\lambda_{BC}):=\sum_{\lambda'}\tau(\lambda',b|\lambda_{BC},y)\,\xi_C(c|z,\lambda'),
\end{equation}
where we write $\lambda_{BC}$ for the ontic state $\lambda$ of the system that Alice sends, to stress that it is the variable shared by the grouped pair. The scenario thereby reduces to the bipartite prepare-and-measure scenario of Sec.~\ref{Sec: Bipartite case}, with Alice as the preparation wing and the $BC$ pair as the measurement wing, and the observed statistics are represented as
\begin{equation}
\label{eq:svet_ontic}
p(a,b,c|x,y,z)
=\sum_{\lambda_{BC}}
p_A(a|x)\,\mu(\lambda_{BC}|P_{a|x})\,
\xi_{BC}(b,c|y,z,\lambda_{BC}).
\end{equation}
In the Svetlichny case, in which Bob and Charlie act as a single receiver, Eq.~\eqref{eq:svet_ontic} holds directly, with an arbitrary joint response function $\xi_{BC}$ (Sec.~\ref{sec:seq_svet}).

Alice's operational equivalence~\eqref{eq:opeqA}, together with preparation noncontextuality, is now exactly the bipartite situation of Sec.~\ref{Sec: Bipartite case}. The Bayesian-inversion step therefore applies identically. The distribution
\begin{equation}
\label{eq:svet_mu}
\mu(\lambda_{BC}):=\sum_a p_A(a|x)\,\mu(\lambda_{BC}|P_{a|x})
\end{equation}
is independent of $x$ by preparation noncontextuality, and
\begin{equation}
\label{eq:svet_xiA}
\xi_A(a|x,\lambda_{BC}):=
\frac{p_A(a|x)\,\mu(\lambda_{BC}|P_{a|x})}{\mu(\lambda_{BC})}
\end{equation}
whenever $\mu(\lambda_{BC})>0$.
Substituting Eqs.~\eqref{eq:svet_mu} and~\eqref{eq:svet_xiA} into Eq.~\eqref{eq:svet_ontic} yields
\begin{equation}
\label{eq:svet_summand}
p(a,b,c|x,y,z)
=\sum_{\lambda_{BC}}
\mu(\lambda_{BC})\,
\xi_A(a|x,\lambda_{BC})\,
\xi_{BC}(b,c|y,z,\lambda_{BC}).
\end{equation}
Equation~\eqref{eq:svet_summand} is the bipartite reduction of the tripartite sequential scenario with the $BC$ pair grouped.

The grouped response function~\eqref{eq:xi_BC_def} has an internal structure. Since Bob's map $\tau$ does not depend on Charlie's input, $\xi_B(b|y,\lambda_{BC}):=\sum_{\lambda'}\tau(\lambda',b|\lambda_{BC},y)$ is a valid response function for Bob, and
\begin{equation}
\label{eq:t2_ordered}
\xi_{BC}(b,c|y,z,\lambda_{BC})
=\xi_B(b|y,\lambda_{BC})\,
\xi_C(c|z,b,y,\lambda_{BC}),
\end{equation}
with
\begin{equation*}
\xi_C(c|z,b,y,\lambda_{BC}):=\frac{\sum_{\lambda'}\tau(\lambda',b|\lambda_{BC},y)\,\xi_C(c|z,\lambda')}{\xi_B(b|y,\lambda_{BC})}
\end{equation*}
whenever $\xi_B(b|y,\lambda_{BC})>0$ (when $\xi_B(b|y,\lambda_{BC})=0$, both sides of Eq.~\eqref{eq:t2_ordered} vanish and $\xi_C$ can be chosen arbitrarily). Equation~\eqref{eq:t2_ordered} is not a further noncontextuality assumption, since it expresses the time ordering $B\to C$ that is built into the common ontological model~\eqref{tripartiteontic}, and it holds in every case except the Svetlichny one. The dependence of $\xi_C$ on $(b,y)$ is the one-way signalling, from the earlier to the later party, that the time-ordered $BC$ pair permits.

Depending on what is assumed about Bob's stage, the grouped response function $\xi_{BC}(\cdot|\lambda_{BC})$ is a local box in the Mermin case (Sec.~\ref{sec:seq_mermin}), a no-signalling box in the NS$_2$ case (Sec.~\ref{sec:seq_ns2}), a box with at most one-way signalling, from Bob to Charlie, in the T$_2$ case (Sec.~\ref{sec:seq_t2}), and an arbitrary box in the Svetlichny case (Sec.~\ref{sec:seq_svet}).

\subsubsection{Sequential version of the Mermin scenario}
\label{sec:seq_mermin}

In the Mermin case, Alice's operational equivalence~\eqref{eq:opeqA} is supplemented by an operational equivalence satisfied by Bob's instrument. Let $\bar T_y:=\sum_b T_{b|y}$ denote the transformation that Bob implements with input $y$ when his outcome is ignored. We require that it does not depend on his input:
\begin{equation}
\label{eq:mermin_obliv}
\bar T_y\;\simeq\;\bar T_{y'}\qquad\forall\,y,y'\in Y,
\end{equation}
where two transformations are operationally equivalent if they give the same statistics for every preparation of the input system and every measurement of the output system. In quantum theory, Eq.~\eqref{eq:mermin_obliv} requires the channel $\sum_b\mathcal I_{b|y}$, where $\{\mathcal I_{b|y}\}_b$ is Bob's instrument for input $y$, to be the same for every $y$, as is the case, for example, if Bob measures one part of the system he receives and passes on the rest. We refer to Eq.~\eqref{eq:mermin_obliv} as Bob's obliviousness condition, since, when Bob's outcome is ignored, the system that Charlie receives carries no information about Bob's input.

Applied to Alice's preparations, Eq.~\eqref{eq:mermin_obliv} implies the operational equivalence of preparations
\begin{equation}
\label{eq:op_eq_Bob}
\sum_{b} p_B(b|P_{a|x},y)\,P_{ab|xy}
\;\simeq\;
\sum_{b} p_B(b|P_{a|x},y')\,P_{ab|xy'},
\end{equation}
which, together with Eq.~\eqref{eq:seq_markov}, yields the no-signalling relation from Bob,
\begin{align}
\label{eq:nsfromb}
\sum_{b}p(a,b,c|x,y,z)
&= p_A(a|x)\sum_{b}p_B(b|P_{a|x},y)\,p_C(c|P_{ab|xy},z)
\nonumber\\
&= p_A(a|x)\sum_{b}p_B(b|P_{a|x},y')\,p_C(c|P_{ab|xy'},z)
\nonumber\\
&= \sum_{b}p(a,b,c|x,y',z).
\end{align}
Note that Eq.~\eqref{eq:mermin_obliv} constrains only the outcome-averaged transformation. The individual preparations $P_{ab|xy}$ may depend on $b$ and $y$, so that Bob's and Charlie's outputs may be correlated given Alice's input and output, as they are in a generic Mermin-local model.

We now show that preparation noncontextuality applied to Eq.~\eqref{eq:opeqA}, together with transformation noncontextuality applied to Eq.~\eqref{eq:mermin_obliv}, recovers the Mermin-local factorization~\eqref{eq:mermin-local}. We proceed in two steps, treating Bob's stage first and Alice's second. Each step is a Bayesian inversion of the kind used in the bipartite case.

\medskip
\noindent\textit{Step 1: Bob's stage.}
In the ontological model, the outcome-averaged transformation $\bar T_y$ is represented by the stochastic map $\sum_b\tau(\lambda',b|\lambda,y)$. Transformation noncontextuality assigns the same stochastic map to operationally equivalent transformations~\cite{Spekkens2005}. Equation~\eqref{eq:mermin_obliv} therefore gives
\begin{equation}
\label{eq:nc_bob}
\sum_b\tau(\lambda',b|\lambda,y)=T(\lambda'|\lambda)\qquad\forall\,y,\lambda,\lambda',
\end{equation}
i.e.\ the ontic state of the system that Charlie receives is distributed, given the ontic state $\lambda$ of the system that Bob receives, independently of Bob's input. Define
\begin{equation}
\label{eq:xi_bob_mermin}
\xi_B(b|y,\lambda,\lambda'):=\frac{\tau(\lambda',b|\lambda,y)}{T(\lambda'|\lambda)}
\end{equation}
whenever $T(\lambda'|\lambda)>0$ (when $T(\lambda'|\lambda)=0$, Eq.~\eqref{eq:nc_bob} gives $\tau(\lambda',b|\lambda,y)=0$ for all $b$ and $y$, and the corresponding terms vanish). By Eq.~\eqref{eq:nc_bob}, $\sum_b\xi_B(b|y,\lambda,\lambda')=1$ for every $y$, so $\xi_B$ is a valid response function. Substituting into the common representation~\eqref{tripartiteontic} gives
\begin{align}
\label{eq:mermin_step1}
p(a,b,c|x,y,z)
&= \sum_{\lambda,\lambda'}
p_A(a|x)\,\mu(\lambda|P_{a|x})\,T(\lambda'|\lambda)
\nonumber\\
&\quad\times\xi_B(b|y,\lambda,\lambda')\,\xi_C(c|z,\lambda').
\end{align}
We now define the composite ontic variable $\tilde\lambda:=(\lambda,\lambda')$ and the distribution $\mu(\tilde\lambda|P_{a|x}):=\mu(\lambda|P_{a|x})\,T(\lambda'|\lambda)$, which is the joint distribution of the ontic states received by Bob and by Charlie when Alice's preparation is $P_{a|x}$ and Bob's outcome is ignored. Writing $\xi_B(b|y,\tilde\lambda)$ and $\xi_C(c|z,\tilde\lambda)$ for the response functions of Eq.~\eqref{eq:mermin_step1}, we obtain
\begin{equation}
\label{eq:mermin_step1b}
p(a,b,c|x,y,z)
=\sum_{\tilde\lambda}
p_A(a|x)\,\mu(\tilde\lambda|P_{a|x})\,\xi_B(b|y,\tilde\lambda)\,\xi_C(c|z,\tilde\lambda).
\end{equation}

\medskip
\noindent\textit{Step 2: Alice's stage.}
Equation~\eqref{eq:mermin_step1b} has exactly the form of Eq.~\eqref{eq:jointfromseq}, with $\tilde\lambda$ playing the role of the ontic variable and $\xi_B(b|y,\tilde\lambda)\,\xi_C(c|z,\tilde\lambda)$ the role of the measurement-side response function. Preparation noncontextuality applied to Eq.~\eqref{eq:opeqA} gives that $\sum_a p_A(a|x)\,\mu(\lambda|P_{a|x})=:\mu(\lambda)$ is independent of $x$. Since $T(\lambda'|\lambda)$ depends neither on $a$ nor on $x$, the same holds for
\begin{equation}
\label{eq:nc_alice_mermin}
\mu(\tilde\lambda):=\sum_a p_A(a|x)\,\mu(\tilde\lambda|P_{a|x})=\mu(\lambda)\,T(\lambda'|\lambda).
\end{equation}
We define
\begin{equation}
\label{eq:xi_alice_mermin}
\xi_A(a|x,\tilde\lambda):=
\frac{p_A(a|x)\,\mu(\tilde\lambda|P_{a|x})}{\mu(\tilde\lambda)}
\end{equation}
whenever $\mu(\tilde\lambda)>0$. Substituting Eqs.~\eqref{eq:nc_alice_mermin} and~\eqref{eq:xi_alice_mermin} into Eq.~\eqref{eq:mermin_step1b} yields
\begin{equation}
\label{eq:mermin_final}
p(a,b,c|x,y,z)
=\sum_{\tilde\lambda}
\mu(\tilde\lambda)\,\xi_A(a|x,\tilde\lambda)\,
\xi_B(b|y,\tilde\lambda)\,\xi_C(c|z,\tilde\lambda),
\end{equation}
which is the Mermin-local factorization~\eqref{eq:mermin-local}. Equivalently, Eq.~\eqref{eq:nc_bob} makes the grouped response function~\eqref{eq:xi_BC_def} a local box, $\xi_{BC}(b,c|y,z,\lambda_{BC})=\sum_{\lambda'}T(\lambda'|\lambda_{BC})\,\xi_B(b|y,\lambda_{BC},\lambda')\,\xi_C(c|z,\lambda')$, and substituting it into Eq.~\eqref{eq:svet_summand} gives Eq.~\eqref{eq:mermin_final} directly. 

\medskip
The converse also holds. Given a Mermin-local model~\eqref{eq:mermin-local}, let Alice's preparations be represented by $\mu(\lambda|P_{a|x}):=\mu(\lambda)\,\xi_A(a|x,\lambda)/p_A(a|x)$, Bob's instrument by $\tau(\lambda',b|\lambda,y):=\delta_{\lambda',\lambda}\,\xi_B(b|y,\lambda)$, i.e.\ Bob reads the ontic state without disturbing it, and Charlie's measurement by $\xi_C(c|z,\lambda')$. This is a model of the form~\eqref{tripartiteontic} that satisfies Eq.~\eqref{eq:prepnc2} for Alice's preparations and Eq.~\eqref{eq:nc_bob} with $T(\lambda'|\lambda)=\delta_{\lambda',\lambda}$. We conclude that a behaviour is Mermin-local if and only if it admits an ontological model of the sequential scenario that is preparation noncontextual with respect to Alice's operational equivalence~\eqref{eq:opeqA} and transformation noncontextual with respect to Bob's obliviousness condition~\eqref{eq:mermin_obliv}.

\subsubsection{Sequential version of the NS$_2$ scenario}
\label{sec:seq_ns2}

In the NS$_2$ case, Alice's operational equivalence~\eqref{eq:opeqA} is supplemented by a condition on Bob that is weaker than his obliviousness condition~\eqref{eq:mermin_obliv}. Let $M_{z,y}$ denote the measurement on the system sent by Alice that consists of Bob's instrument with input $y$, with its outcome ignored, followed by Charlie's measurement $z$. We require that
\begin{equation}
\label{eq:ns2_obliv}
M_{z,y}\;\simeq\;M_{z,y'}\qquad\forall\,y,y'\in Y,\ z\in Z,
\end{equation}
where two measurements are operationally equivalent if they give the same statistics for every preparation of the system that Bob receives. In quantum theory, Eq.~\eqref{eq:ns2_obliv} requires the effect $\sum_b\mathcal I^\dagger_{b|y}(C_{c|z})$, where $C_{c|z}$ is the effect of Charlie's outcome $c$ for input $z$, to be the same for every $y$. Unlike Eq.~\eqref{eq:mermin_obliv}, Eq.~\eqref{eq:ns2_obliv} concerns only the measurements $z$ of the scenario. Since other measurements of Charlie may still distinguish Bob's inputs, neither Bob's outcome-averaged transformations nor the preparations in Eq.~\eqref{eq:op_eq_Bob} need be operationally equivalent for different $y$, and only measurement noncontextuality applies to Bob's stage. Evaluated on Alice's preparations, Eq.~\eqref{eq:ns2_obliv} yields the no-signalling relation from Bob~\eqref{eq:nsfromb}, as in the Mermin case.

In the ontological model~\eqref{tripartiteontic}, $M_{z,y}$ is represented by the response function $\sum_{\lambda'}\sum_b\tau(\lambda',b|\lambda_{BC},y)\,\xi_C(c|z,\lambda')=\sum_b\xi_{BC}(b,c|y,z,\lambda_{BC})$, with $\xi_{BC}$ as in Eq.~\eqref{eq:xi_BC_def}. Measurement noncontextuality assigns the same response function to operationally equivalent measurements~\cite{Spekkens2005}, so Eq.~\eqref{eq:ns2_obliv} gives
\begin{equation}
\label{eq:mnc_bob}
\sum_b\xi_{BC}(b,c|y,z,\lambda_{BC})=\sum_b\xi_{BC}(b,c|y',z,\lambda_{BC})
\end{equation}
for all $c,y,y',z$ and every $\lambda_{BC}$. By Eq.~\eqref{eq:t2_ordered}, $\sum_c\xi_{BC}(b,c|y,z,\lambda_{BC})=\xi_B(b|y,\lambda_{BC})$ does not depend on $z$, so that, together with Eq.~\eqref{eq:mnc_bob}, $\xi_{BC}(\cdot|\lambda_{BC})$ is a no-signalling box for every $\lambda_{BC}$ [Eq.~\eqref{eq:ns_box}]. Equation~\eqref{eq:svet_summand}, which follows from preparation noncontextuality applied to Eq.~\eqref{eq:opeqA}, therefore has the form of the $BC|A$ term of the NS$_2$ decomposition~\eqref{eq:ns2}.

Conversely, given such a term, let Alice's preparations be represented by $\mu(\lambda_{BC}|P_{a|x}):=\mu(\lambda_{BC})\,\xi_A(a|x,\lambda_{BC})/p_A(a|x)$. Let Bob output $b$ with probability $\xi_B(b|y,\lambda_{BC}):=\sum_c\xi^{\mathrm{NS}}_{BC}(b,c|y,z,\lambda_{BC})$, which does not depend on $z$, and pass on $\lambda_{BC}$, $b$ and $y$, and let Charlie output $c$ with probability $\xi^{\mathrm{NS}}_{BC}(b,c|y,z,\lambda_{BC})/\xi_B(b|y,\lambda_{BC})$. This is a model of the form~\eqref{tripartiteontic} that reproduces the term and satisfies Eq.~\eqref{eq:prepnc2} for Alice's preparations and Eq.~\eqref{eq:mnc_bob}, since $\sum_b\xi^{\mathrm{NS}}_{BC}(b,c|y,z,\lambda_{BC})$ does not depend on $y$. We conclude that a behaviour has the form of the $BC|A$ term of Eq.~\eqref{eq:ns2} if and only if it admits an ontological model of the sequential scenario that is preparation noncontextual with respect to Alice's operational equivalence~\eqref{eq:opeqA} and measurement noncontextual with respect to Eq.~\eqref{eq:ns2_obliv}. The correspondence is exact, unlike for T$_2$ (Sec.~\ref{sec:seq_t2}), since a no-signalling box can be realized in either time ordering of the pair. The $AC|B$ and $AB|C$ terms are obtained from the sequential scenarios in which Bob, respectively Charlie, is the lone preparation party, and convex mixtures of the three sequential scenarios give exactly the NS$_2$-local behaviours.

Measurement noncontextuality is weaker than the transformation noncontextuality of the Mermin case. It constrains only Charlie's response averaged over Bob's output, and not, as Eq.~\eqref{eq:nc_bob} does, the ontic state that Charlie receives, so it leaves room for a nonlocal box between Bob and Charlie at fixed $\lambda_{BC}$. For instance, if Bob outputs a uniformly random $b$ and passes on $b$ and $y$, and Charlie outputs $c=b\oplus yz$, then Eq.~\eqref{eq:mnc_bob} holds, Eq.~\eqref{eq:nc_bob} does not, and Bob's and Charlie's outputs satisfy $b\oplus c=yz$ in every run, a correlation that no Mermin-local model reproduces.

In the Mermin case, transformation noncontextuality cannot be replaced by preparation and measurement noncontextuality, even though Eq.~\eqref{eq:mermin_obliv} implies Eqs.~\eqref{eq:op_eq_Bob} and~\eqref{eq:ns2_obliv}. Applied to Eq.~\eqref{eq:op_eq_Bob}, preparation noncontextuality only gives that $\sum_\lambda\mu(\lambda|P_{a|x})\sum_b\tau(\lambda',b|\lambda,y)$ is independent of $y$, which is Eq.~\eqref{eq:nc_bob} averaged over $\lambda$. The correlations of the Greenberger--Horne--Zeilinger (GHZ) argument~\cite{GHSZ1990,Mermin1990} show that this is not enough. All inputs and outputs are bits, and $a\oplus b\oplus c=xyz$ whenever $x\oplus y\oplus z=1$, which no Mermin-local model reproduces. In the sequential scenario, these correlations arise in quantum theory if Alice prepares the two-qubit states steered from a GHZ state, and Bob measures the first qubit and passes on the second, which Charlie measures. Bob's outcome-averaged channel is then the partial trace over the first qubit for both of his inputs, so that Eq.~\eqref{eq:mermin_obliv} holds. The same correlations are reproduced by the following ontological model. The ontic state $\lambda=(\lambda_0,\lambda_1)$ consists of two uniformly random bits, and Alice outputs $a=\lambda_x$. Bob outputs a uniformly random bit $b$ and passes on $\lambda'=(\lambda'_0,\lambda'_1)$, where $\lambda'_z=b\oplus\lambda_{1\oplus y\oplus z}\oplus yz$, and Charlie outputs $c=\lambda'_z$. When Bob's output is ignored, $\lambda'$ is uniformly random for every $P_{a|x}$ and every $y$, and $c$ is uniformly random for every $\lambda$, $y$ and $z$. The model is therefore preparation noncontextual with respect to Eqs.~\eqref{eq:opeqA} and~\eqref{eq:op_eq_Bob}, and measurement noncontextual with respect to Eq.~\eqref{eq:ns2_obliv}. Equation~\eqref{eq:nc_bob}, however, fails, since $\lambda'_0\oplus\lambda'_1=\lambda_0\oplus\lambda_1\oplus y$ depends on $y$ for every $\lambda$.

\subsubsection{Sequential version of the T$_2$ scenario}
\label{sec:seq_t2}

In the T$_2$ case, only Alice's operational equivalence~\eqref{eq:opeqA} is imposed, and nothing is assumed about Bob's instrument. Substituting Eq.~\eqref{eq:t2_ordered} into Eq.~\eqref{eq:svet_summand} gives
\begin{equation}
\begin{split}
\label{eq:t2_final}
&p(a,b,c|x,y,z)
= \\ &\sum_{\lambda_{BC}}
\mu(\lambda_{BC})\,
\xi_A(a|x,\lambda_{BC})\,
\xi_B(b|y,\lambda_{BC})\,
\xi_C(c|z,b,y,\lambda_{BC}),
\end{split}
\end{equation}
which has the form of the $BC|A$ summand of the T$_2$ decomposition~\eqref{eq:t2} for the ordering $B<C$, the one realized in the sequential scenario. Conversely, every model of the form~\eqref{eq:t2_final} is realized in the sequential scenario, with Bob passing on to Charlie the values of $\lambda_{BC}$, $b$ and $y$. Models of this form, in which the time ordering within the grouped pair is fixed in advance, are also considered in Appendix~A of Ref.~\cite{Bancal2013}, and Ref.~\cite{Dutta2020} calls them asymmetric time-ordered bilocal models.

Two considerations are in order. First, as in the NS$_2$ case, a single sequential scenario recovers only the $BC|A$ summand, and convex mixtures of the three sequential scenarios give decompositions of the form~\eqref{eq:t2} in which each grouped pair has a fixed time ordering. Second, the sequential scenario fixes the time ordering $B<C$ in advance, and Eq.~\eqref{eq:t2_final} has to reproduce the statistics in this ordering only. The T$_2$ decomposition~\eqref{eq:t2} additionally requires a decomposition for the ordering $C<B$, with the same weights and the same response function of the lone party, reproducing the same statistics (Sec.~\ref{sec:tripartite_bell}). This requirement, which makes every T$_2$ correlation no-signalling~\cite{Bancal2013}, has no counterpart in a single sequential scenario, in which Bob may signal to Charlie. The sequential model is therefore strictly weaker than the $BC|A$ summand of T$_2$, and a T$_2$ inequality is also a noncontextuality inequality for the sequential scenario, with the same bound, if and only if its bound also holds for the $BC|A$ term with the fixed ordering $B<C$. This is the case for the inequality of Sec.~\ref{sec:pom_new} (Theorem~\ref{theorem1}), but not for every T$_2$ inequality. For instance, exchanging the roles of Alice and Bob in that inequality gives a T$_2$ inequality whose bound fails for the $BC|A$ term with the ordering $B<C$, since the original inequality is violated when Alice and Charlie are grouped with the ordering $A<C$ (see the discussion after Theorem~\ref{theorem1}). In the terms of Ref.~\cite{Bancal2013}, which reads T$_2$ models as simulations in which the parties receive their inputs in a sequence whose order is arbitrary and not fixed in advance, the sequential model is the analogue in which this order is fixed in advance. The mismatch with T$_2$ thus concerns the time ordering, and not signalling as such. Indeed, in the Svetlichny case both descriptions allow signalling within the pair, and the correspondence is exact.

\subsubsection{Sequential version of the Svetlichny scenario}
\label{sec:seq_svet}

In the sequential Svetlichny scenario, the time ordering within the grouped pair is dropped, and Bob and Charlie act as a single receiver, which obtains both inputs $y,z$ before producing the outputs $b,c$ (equivalently, Bob and Charlie may communicate in both directions before producing their outputs), while the time ordering between Alice and the pair is retained. The factorization~\eqref{eq:seq_markov} then holds only between Alice and the pair, $p(a,b,c|x,y,z)=p_A(a|x)\,p_{BC}(b,c|P_{a|x},y,z)$, and the common ontological model~\eqref{tripartiteontic} is replaced by Eq.~\eqref{eq:svet_ontic} with an arbitrary joint response function $\xi_{BC}(b,c|y,z,\lambda_{BC})$, so that the two parties in the grouped pair may exhibit arbitrary bipartite correlations, including two-way signalling. Alice's operational equivalence~\eqref{eq:opeqA} is then required with respect to every measurement of the joint receiver. This parallels the reading of Svetlichny models as simulations in which all parties receive their inputs at the same time and then communicate~\cite{Bancal2013}.

The bipartite reduction [Eqs.~\eqref{eq:svet_ontic}--\eqref{eq:svet_summand}] applies unchanged, since it makes no use of the internal structure of $\xi_{BC}$, and ends at Eq.~\eqref{eq:svet_summand}, which, with $\xi_{BC}$ unrestricted, is exactly the $BC|A$ summand of the Svetlichny decomposition~\eqref{eq:svetlichny}. As in the NS$_2$ and T$_2$ cases, the $AC|B$ and $AB|C$ summands are obtained from the sequential scenarios in which Bob, respectively Charlie, is the lone preparation party. Unlike in the T$_2$ case, however, the correspondence is exact. Consider a convex mixture of the three sequential scenarios, in which a classical variable, distributed according to the weights of the three terms of Eq.~\eqref{eq:svetlichny}, selects which party prepares. If each scenario admits a model that is noncontextual with respect to the operational equivalence of its lone party, the resulting behaviour admits a decomposition of the form~\eqref{eq:svetlichny}, and every behaviour with such a decomposition arises in this way. The Svetlichny-local behaviours are those among them that are no-signalling (Sec.~\ref{sec:tripartite_bell}).

\subsubsection*{From nonlocality to contextuality}

We can now state what we mean when we say that a nonlocality argument becomes a proof of contextuality. As in the bipartite case, a tripartite Bell experiment can be reinterpreted as a sequential one, in which Alice's measurement remotely prepares the joint system of Bob and Charlie, and Bob measures his part of it and passes on the rest to Charlie. The behaviour of this sequential experiment is the Bell behaviour $p(a,b,c|x,y,z)$ itself. It satisfies Eq.~\eqref{eq:opeqA} whenever no-signalling from Alice holds for every measurement on the system of Bob and Charlie, as in quantum theory, and Eqs.~\eqref{eq:mermin_obliv} and~\eqref{eq:ns2_obliv}, since Bob's outcome-averaged transformation discards his part for every input. If the behaviour is not Mermin-local, it admits of no model of the sequential scenario that is preparation noncontextual with respect to Eq.~\eqref{eq:opeqA} and transformation noncontextual with respect to Eq.~\eqref{eq:mermin_obliv}. If the behaviour is not NS$_2$-local, it admits of no model that is preparation noncontextual with respect to Eq.~\eqref{eq:opeqA} and measurement noncontextual with respect to Eq.~\eqref{eq:ns2_obliv}. If the behaviour is not Svetlichny-local, it admits of no model that is preparation noncontextual with respect to Eq.~\eqref{eq:opeqA} alone, and the same holds if the behaviour violates a T$_2$ inequality whose bound also holds for the model~\eqref{eq:t2_final}.

The converse direction, from sequential behaviours to Bell behaviours, is where the tripartite case differs from the bipartite one. There, the time ordering and Eq.~\eqref{eq:opeq} together are equivalent to no-signalling, so every sequential behaviour has a Bell counterpart. In the tripartite chain, the time ordering and Eq.~\eqref{eq:opeqA} imply every no-signalling condition except the one from Bob, Eq.~\eqref{eq:nsfromb}, which only a condition on Bob, as in the Mermin and NS$_2$ cases, can supply. Without it, the sequential scenario also contains behaviours in which Bob signals to Charlie, and in the Svetlichny case, where the time ordering within the pair is dropped, also behaviours in which Charlie signals to Bob. Such behaviours have no Bell counterpart.

Table~\ref{tab:summary} summarizes the four cases. The inclusions between the Mermin-, NS$_2$-, T$_2$- and Svetlichny-local sets are mirrored by weaker conditions on Bob's stage, from transformation noncontextuality with respect to Eq.~\eqref{eq:mermin_obliv}, to measurement noncontextuality with respect to the weaker Eq.~\eqref{eq:ns2_obliv}, to no condition. The T$_2$ and Svetlichny cases share the same assumption and differ in the sequential scenario, in which the time ordering of Bob and Charlie is kept or dropped.

In terms of sets, let $\mathcal{NS}$ denote the set of no-signalling behaviours, and let $\mathcal L_{\mathrm M}$, $\mathcal L_{\mathrm{NS}_2}$, $\mathcal L_{\mathrm T_2}$ and $\mathcal L_{\mathrm S}$ denote the sets of Mermin-, NS$_2$-, T$_2$- and Svetlichny-local behaviours, which are subsets of $\mathcal{NS}$ (Sec.~\ref{sec:tripartite_bell}). Let $\mathcal N^{K}_{\mathrm M}$, $\mathcal N^{K}_{\mathrm{NS}_2}$, $\mathcal N^{K}_{\mathrm T_2}$ and $\mathcal N^{K}_{\mathrm S}$ denote the sets of behaviours that admit of a noncontextual model, in the sense of Table~\ref{tab:summary}, of the corresponding sequential scenario in which party $K\in\{A,B,C\}$ acts first, with the order of the other two parties fixed in the Mermin, NS$_2$ and T$_2$ cases. The correspondences established above then read
\begin{equation}
\label{eq:set_summary}
\begin{split}
\mathcal L_{\mathrm M}&=\mathcal N^{A}_{\mathrm M},\\
\mathcal L_{\mathrm{NS}_2}&=\operatorname{conv}\big(\mathcal N^{A}_{\mathrm{NS}_2}\cup\mathcal N^{B}_{\mathrm{NS}_2}\cup\mathcal N^{C}_{\mathrm{NS}_2}\big),\\
\mathcal L_{\mathrm T_2}&\subsetneq\mathcal{NS}\cap\operatorname{conv}\big(\mathcal N^{A}_{\mathrm T_2}\cup\mathcal N^{B}_{\mathrm T_2}\cup\mathcal N^{C}_{\mathrm T_2}\big),\\
\mathcal L_{\mathrm S}&=\mathcal{NS}\cap\operatorname{conv}\big(\mathcal N^{A}_{\mathrm S}\cup\mathcal N^{B}_{\mathrm S}\cup\mathcal N^{C}_{\mathrm S}\big).
\end{split}
\end{equation}
The intersection with $\mathcal{NS}$ accounts for the fact that, in the T$_2$ and Svetlichny sequential models, the two parties acting after the first may signal to each other, in one direction and in both directions, respectively. The inclusion for T$_2$ follows from Sec.~\ref{sec:seq_t2}, and it is strict even among no-signalling behaviours.\footnote{For instance, let $\lambda=(\lambda_0,\lambda_1)$ be two uniformly random bits, and let $a=\lambda_x$, $b=\lambda_0$ and $c=\lambda_0\oplus z(1\oplus y\oplus\lambda_1)$. This behaviour has the form~\eqref{eq:t2_final}, so it belongs to $\mathcal N^{A}_{\mathrm T_2}$. It is no-signalling, since $(a,b)$ does not depend on $z$, $(b,c)$ does not depend on $x$, and $(a,c)$ does not depend on $y$, because $c$ depends on $y$ only when $z=1$, in which case it is a uniformly random bit independent of $a$. Yet it gives $\langle A_0C_0\rangle+\langle A_0B_0\rangle+\langle B_1C_0\rangle+\langle A_1B_1C_1\rangle-\langle A_1B_0C_1\rangle=5$, whereas the T$_2$-local bound of this expression is $3$, since it is obtained from $\mathcal B$ in Eq.~\eqref{eq:pom_B}, whose T$_2$-local bound is $3$, by exchanging the roles of Alice and Bob, which leaves the set of T$_2$-local behaviours invariant.}

\begin{table*}[t]
\caption{The four correspondences of Sec.~\ref{sec:tripartite}. For NS$_2$, T$_2$ and Svetlichny, the Bell models are convex mixtures over the three bipartitions, and the second column gives the constraint on the grouped pair in each term. The sequential scenario in which Alice acts first recovers the term in which she is the lone party, and convex mixtures of the three sequential scenarios, which differ in the party acting first, recover the full models. PNC, TNC and MNC stand for preparation, transformation and measurement noncontextuality with respect to the operational equivalences~\eqref{eq:opeqA}, \eqref{eq:mermin_obliv} and~\eqref{eq:ns2_obliv}, respectively. Each correspondence is exact, except for T$_2$ ($^*$), where the noncontextual sequential models are strictly more general, since the sequential scenario fixes the time ordering of Bob and Charlie in advance.}
\label{tab:summary}
\centering
\setlength{\tabcolsep}{8pt}
\renewcommand{\arraystretch}{1.2}
\begin{tabular}{l|l|l}
\hline\hline
Scenario & Locality in the Bell scenario & Noncontextuality in the sequential scenario\\
\hline
Mermin & each party responds only to its own input & PNC for Alice, TNC for Bob\\
NS$_2$ & grouped pair no-signalling & PNC for Alice, MNC for Bob and Charlie\\
T$_2$ & grouped pair time-ordered, for both orders & PNC for Alice$^*$\\
Svetlichny & grouped pair unconstrained & PNC for Alice, with Bob and Charlie as a single receiver\\
\hline\hline
\end{tabular}
\end{table*}

\section{Tripartite parity-oblivious multiplexing game}
\label{sec:pom_new}

In parity-oblivious multiplexing (POM)~\cite{Spekkens2009}, Alice encodes two bits in a system that she sends to Bob, who must output the bit selected by his input. The system must carry no information about the parity of the two bits. If the parity is taken as Alice's input and her first bit as her output, this constraint is the operational equivalence~\eqref{eq:opeq} of Sec.~\ref{Sec: Bipartite case}, Bob succeeds if and only if the two outputs satisfy the winning condition of the CHSH game~\cite{Clauser1969}, and the probability of success is $1/2$ plus one eighth of the CHSH expression. In this section we construct a tripartite version of POM, in which Bob passes the system on to Charlie, and whose winning probability is a linear function of the Bell expression in a T$_2$ inequality of Bancal \emph{et al.}~\cite{Bancal2013}. Prepare-and-measure games whose figure of merit is a Bell expression and whose noncontextual bound follows from an obliviousness constraint have been studied in Refs.~\cite{Hameedi2017,Pan2021}, and games in which several receivers act in sequence on the same system in Refs.~\cite{Mohan2019,Anwer2021,Mukherjee2021}.

\subsection{The game and its noncontextual bound}
\label{sec:pom_game}

The game is played by Alice, Bob and Charlie, in this order, in the sequential scenario of Sec.~\ref{Sec:tripartite_sequential}. In each round, Alice receives an input $x\in\{0,1\}$, produces an output $a\in\{0,1\}$ and sends a system to Bob. Bob receives an input $y\in\{0,1\}$, applies an instrument to the system, obtaining an output $b\in\{0,1\}$, and passes the system on to Charlie. Charlie receives an input $z\in\{0,1\}$ and measures the system, obtaining an output $c\in\{0,1\}$. Each party knows only its own input.

The game has one rule. When Alice's output is ignored, the system she sends must carry no information about her input to Bob and Charlie, taken together. In other words, the mixtures $\sum_a p_A(a|x)P_{a|x}$ for $x=0$ and $x=1$ must give the same statistics for every instrument of Bob followed by every measurement of Charlie. This is the operational equivalence~\eqref{eq:opeqA},
\begin{equation}
\sum_a p_A(a|0)\,P_{a|0}\;\simeq\;\sum_a p_A(a|1)\,P_{a|1},
\tag{\ref{eq:opeqA}}
\end{equation}
which in quantum theory requires the average state $\sum_a p_A(a|x)\rho_{a|x}$ to be the same for both inputs. As in POM, the rule constrains only what Alice sends. What Bob passes on to Charlie may depend on Bob's input and output.

There are five types of round, labelled $\varphi$, $\eta$, $\chi$, $\nu$ and $\omega$. Each type fixes the inputs and the condition on the outputs under which the round is won, with $\oplus$ denoting addition modulo $2$,
\begin{equation}
\label{eq:pom_conditions}
\begin{array}{ccc}
\text{type} & (x,y,z) & \text{won if}\\
\hline
\varphi & (x,0,0) & b\oplus c=0\\
\eta & (0,0,0) & a\oplus b=0\\
\chi & (1,0,0) & a\oplus c=0\\
\nu & (0,1,1) & a\oplus b\oplus c=1\\
\omega & (1,1,1) & a\oplus b\oplus c=0
\end{array}
\end{equation}
In $\varphi$ rounds, $x$ is chosen uniformly at random. Since each party knows only its own input, the parties do not know which type of round they are playing. Bob's output is not checked in $\chi$ rounds, but Bob still acts in them, with input $y=0$, and we will see after Theorem~\ref{theorem1} that this is essential. The score of a strategy is the sum of its probabilities of winning the five types of round,
\begin{equation}
\label{eq:pom_payoff_def}
S:=p(\varphi)+p(\eta)+p(\chi)+p(\nu)+p(\omega),
\end{equation}
which is five times the probability of winning when the type of round is chosen uniformly at random. Without the rule~\eqref{eq:opeqA} the game would be trivial. If Charlie could learn Alice's input, the strategy in which Alice and Bob always output $0$ and Charlie outputs $c=z(1\oplus x)$ would win every round, giving $S=5$.

To relate $S$ to the inequality of Bancal \emph{et al.}, we write each winning probability in terms of a correlator. We represent the outputs by the signs $A_x:=(-1)^a$, $B_y:=(-1)^b$ and $C_z:=(-1)^c$, where the subscript records the input. The correlator of some of the outputs in a given type of round is the average of the product of their signs. For instance, in $\eta$ rounds
\begin{equation}
\langle A_0B_0\rangle:=\sum_{a,b,c}(-1)^{a\oplus b}\,p(a,b,c|0,0,0),
\end{equation}
which is the probability that $a\oplus b=0$ minus the probability that $a\oplus b=1$. As these two probabilities add up to $1$, the probability of winning an $\eta$ round is $p(\eta)=\tfrac12(1+\langle A_0B_0\rangle)$. In the same way, with each correlator computed in the rounds of the corresponding type,
\begin{equation}
\label{eq:pom_probs}
\begin{split}
p(\varphi)&=\tfrac12\big(1+\langle B_0C_0\rangle\big),\quad\;\;\, p(\chi)=\tfrac12\big(1+\langle A_1C_0\rangle\big),\\
p(\nu)&=\tfrac12\big(1-\langle A_0B_1C_1\rangle\big),\quad p(\omega)=\tfrac12\big(1+\langle A_1B_1C_1\rangle\big),
\end{split}
\end{equation}
where the minus sign in $p(\nu)$ comes from the condition $a\oplus b\oplus c=1$. Adding the five probabilities, the score~\eqref{eq:pom_payoff_def} becomes
\begin{equation}
\label{eq:pom_payoff_bridge}
S=\frac52+\frac{\mathcal B}{2},
\end{equation}
with
\begin{equation}
\label{eq:pom_B}
\begin{split}
\mathcal B:={}&\langle B_0C_0\rangle+\langle A_0B_0\rangle+\langle A_1C_0\rangle\\
&+\langle A_1B_1C_1\rangle-\langle A_0B_1C_1\rangle .
\end{split}
\end{equation}
This is the left-hand side of a T$_2$ inequality, $\mathcal B\le3$, of Bancal \emph{et al.}~\cite{Bancal2013} [their Eq.~(42), class 99 in their classification], with their parties $(A,B,C)$ relabelled as $(B,C,A)$. They use it to exhibit quantum correlations that are genuinely tripartite nonlocal in the T$_2$ sense and yet Svetlichny-local. Its Svetlichny-local bound is $5$, the largest value that $\mathcal B$ can take.

In Ref.~\cite{Bancal2013}, the two-party terms of $\mathcal B$ are marginal correlators, in which the output of the third party is ignored, and they do not depend on the input of the third party because Bell behaviours are no-signalling. Sequential behaviours need not be no-signalling, so in the game we check this term by term. The correlator $\langle A_0B_0\rangle$ does not depend on $z$, since Charlie acts after Alice and Bob [Eq.~\eqref{eq:seq_markov}], and $\langle B_0C_0\rangle$ does not depend on $x$, by the rule~\eqref{eq:opeqA} [Eq.~\eqref{eq:nosigA2BC}]. The correlator of $a$ and $c$, instead, may depend on $y$, since Bob may signal his input to Charlie. This is why the game fixes $y=0$ in $\chi$ rounds, in which $\langle A_1C_0\rangle$ is computed.

\begin{thm}\label{theorem1}
In every ontological model of the game that is preparation noncontextual with respect to the operational equivalence~\eqref{eq:opeqA},
\begin{equation}
\label{eq:322_seq_ineq}
S\le4,\quad\text{or equivalently}\quad\mathcal B\le3 .
\end{equation}
The bound is tight.
\end{thm}

\begin{proof}
By Sec.~\ref{sec:seq_t2}, preparation noncontextuality gives the statistics the form~\eqref{eq:t2_final}, where we write $\lambda$ for $\lambda_{BC}$. For each $\lambda$, Alice's output depends on her input, Bob's output on his input, and Charlie's output on his input and on Bob's input and output. Every response function is a mixture of deterministic ones, and the weights of the mixture can be absorbed into the distribution $\mu(\lambda)$. Since $\mathcal B$ is linear in $\mu$, it suffices to consider deterministic responses, $a=a_x(\lambda)$, $b=b_y(\lambda)$ and $c=c_{yzb}(\lambda)$, and to show that $\mathcal B\le3$ for each $\lambda$. We fix $\lambda$ and use the same symbols for the corresponding signs, writing for instance $a_x$ for $(-1)^{a_x(\lambda)}$.

In a round with Bob's input $y$, Bob's output is $b_y$. Charlie's output is therefore $c_{00}:=c_{0\,0\,b_0}$ in the rounds with $(y,z)=(0,0)$, which are the $\varphi$, $\eta$ and $\chi$ rounds, and $c_{11}:=c_{1\,1\,b_1}$ in the rounds with $(y,z)=(1,1)$. In particular, Charlie's output is the same in $\varphi$ and $\chi$ rounds, because Bob acts in both with $y=0$. The five correlators in Eq.~\eqref{eq:pom_B} are thus $b_0c_{00}$, $a_0b_0$, $a_1c_{00}$, $a_1b_1c_{11}$ and $a_0b_1c_{11}$, and
\begin{equation}
\label{eq:pom_integrand}
\mathcal B=b_0c_{00}+a_0b_0+a_1c_{00}+(a_1-a_0)\,b_1c_{11}.
\end{equation}
If $a_1=a_0$, the last term vanishes and $\mathcal B\le3$. If $a_1=-a_0$, the last term is at most $2$, while the first three terms add up to $b_0c_{00}+a_0(b_0-c_{00})$, which is $1$ if $b_0=c_{00}$ and at most $-1+2=1$ if $b_0=-c_{00}$. Hence $\mathcal B\le3$ in both cases. The bound is attained by the strategy in which every party always outputs $0$, which wins every type of round except $\nu$, so that $S=4$.
\end{proof}

Bob's presence in $\chi$ rounds, with the same input $y=0$ as in $\varphi$ rounds, is essential. If Bob were absent from $\chi$ rounds, Charlie's output there would be a new variable $c'(\lambda)$, unrelated to the output $c_{00}(\lambda)$ of $\varphi$ rounds. The choice $b_0=c_{00}=a_0$, $c'=a_1=-a_0$ and $b_1c_{11}=-a_0$ would then win every type of round, giving $S=5$ in a noncontextual model. The same happens if Bob's input in $\chi$ rounds is $y=1$.

We note that the proof uses only the grouping of Bob and Charlie, Eq.~\eqref{eq:svet_summand}, and not the order in which they act. Since $y=z$ in every round, for each $\lambda$ the outputs of Bob and Charlie in a round are fixed by the common value of $y$ and $z$. The bound $S\le4$ therefore holds also in the Svetlichny sequential scenario of Sec.~\ref{sec:seq_svet}, in which Bob and Charlie act as a single receiver. In contrast, $\mathcal B$ reaches $5$ in the Svetlichny sequential scenario in which Bob is the lone preparation party and Alice and Charlie act as a single receiver, since Charlie can then learn $x$ and use the strategy given above that wins every round.

We based the game on a T$_2$ inequality because, as Theorem~\ref{theorem1} shows, its noncontextual bound needs no assumption on Bob's instrument. A game based on the Mermin inequality would need, in addition, the conditions on Bob of Sec.~\ref{sec:seq_mermin}, without which its noncontextual bound equals its algebraic maximum.

\subsection{Quantum strategy}
\label{sec:pom_quantum}

The following qubit strategy violates the bound of Theorem~\ref{theorem1}. Alice outputs a uniformly random bit $a$. If $x=0$ she sends the state $|a\rangle$, and if $x=1$ she sends $|{+}\rangle$ for $a=0$ and $|{-}\rangle$ for $a=1$, where $\{|0\rangle,|1\rangle\}$ and $\{|{+}\rangle,|{-}\rangle\}$ are the eigenbases of the Pauli operators $Z$ and $X$. For both inputs the average state is $\mathbb I/2$, so the rule~\eqref{eq:opeqA} holds. Bob measures $(Z+X)/\sqrt2$ if $y=0$ and $(X-Z)/\sqrt2$ if $y=1$, with output $b=0$ for the eigenvalue $+1$ and $b=1$ for $-1$. He then sends Charlie the state $|b\rangle$ if $y=0$ and the state $|0\rangle$ if $y=1$, and Charlie measures $Z$ for both inputs. Hence $c=b$ in the rounds with $y=0$ and $c=0$ in those with $y=1$, so that $\langle B_0C_0\rangle=1$, $\langle A_1C_0\rangle=\langle A_1B_0\rangle$ and $\langle A_xB_1C_1\rangle=\langle A_xB_1\rangle$. Each correlator $\langle A_xB_y\rangle$ is the scalar product of the Bloch vector of Alice's state for $a=0$, which is $\hat z$ for $x=0$ and $\hat x$ for $x=1$, with that of Bob's observable, which is $(\hat z+\hat x)/\sqrt2$ for $y=0$ and $(\hat x-\hat z)/\sqrt2$ for $y=1$. This gives
\begin{equation}
\label{eq:pom_qcorr}
\langle A_0B_0\rangle=\langle A_1C_0\rangle=\langle A_1B_1C_1\rangle=-\langle A_0B_1C_1\rangle=\tfrac{1}{\sqrt2},
\end{equation}
so that $\mathcal B=1+2\sqrt2\approx3.83$ and
\begin{equation}
\label{eq:pom_qvalue}
S_Q=3+\sqrt2\approx4.41>4 .
\end{equation}

This strategy is optimal. Ref.~\cite{Bancal2013} reports the value $3.82843$ for the quantum maximum of $\mathcal B$ in the Bell scenario, found with three-qubit states and certified numerically with the Navascu\'es--Pironio--Ac\'in hierarchy~\cite{NPA2007,NPA2008}. The following proposition shows analytically that the maximum is $1+2\sqrt2$, both in the game and in the Bell scenario.

\begin{proposition}\label{prop:qbound}
In every quantum strategy of the game, $\mathcal B\le1+2\sqrt2$, and hence $S\le3+\sqrt2$. The same bound on $\mathcal B$ holds for every quantum behaviour in the tripartite Bell scenario.
\end{proposition}

\begin{proof}
We first represent Alice's preparations as the result of a measurement on one half of an entangled state. Let $\rho_{a|x}$ be the state that Alice sends, $\tau_{a|x}:=p_A(a|x)\rho_{a|x}$, and $\rho:=\sum_a\tau_{a|x}$, which by the rule~\eqref{eq:opeqA} does not depend on $x$. Let $|\psi\rangle=\sum_i\sqrt{p_i}\,|i\rangle_R|i\rangle_S$ be a purification of $\rho=\sum_ip_i|i\rangle\langle i|$, where $S$ is the system that Alice sends and $R$ is an auxiliary copy of the support of $\rho$. By the Schr\"odinger--HJW theorem~\cite{HJW1993}, the operators $E_{a|x}:=(\rho^{-1/2}\tau_{a|x}\rho^{-1/2})^{T}$ on $R$, with the inverse taken on the support of $\rho$ and the transpose in the basis $\{|i\rangle\}$, form a POVM for each $x$, and $\Tr_R[(E_{a|x}\otimes\mathbb I)|\psi\rangle\langle\psi|]=\tau_{a|x}$. Measuring $\{E_{a|x}\}$ on $R$ thus prepares $S$ in the state $\rho_{a|x}$ with probability $p_A(a|x)$.

Next, for each pair of inputs $(y,z)$, Bob's instrument followed by Charlie's measurement defines a POVM $\{M^{yz}_{bc}\}$ on $S$. The operators $\sigma^{yz}_{bc}:=\Tr_S[(\mathbb I\otimes M^{yz}_{bc})|\psi\rangle\langle\psi|]$ on $R$ are positive and add up to $\rho_R:=\Tr_S|\psi\rangle\langle\psi|$, and $p(a,b,c|x,y,z)=\Tr[E_{a|x}\sigma^{yz}_{bc}]$. Let $A_x:=E_{0|x}-E_{1|x}$, so that $-\mathbb I\le A_x\le\mathbb I$, and write $b,c\in\{\pm1\}$ for the signs of the outputs. Since the game uses only $(y,z)=(0,0)$ and $(1,1)$, Eq.~\eqref{eq:pom_B} reads
\begin{equation}
\label{eq:quantbancal}
\begin{split}
\mathcal B={}&\sum_{b,c}\Tr\big[\sigma^{00}_{bc}\,(bc\,\mathbb I+bA_0+cA_1)\big]\\
&+\sum_{b,c}bc\,\Tr\big[\sigma^{11}_{bc}\,(A_1-A_0)\big].
\end{split}
\end{equation}

We now bound the operators in brackets. If $b=c$, then $bc\,\mathbb I+bA_0+cA_1=\mathbb I\pm(A_0+A_1)\le\mathbb I+|A_0+A_1|$. If $b=-c$, it equals $-\mathbb I\pm(A_0-A_1)\le\mathbb I$, since $|A_0-A_1|\le2\,\mathbb I$. Moreover, $bc\,(A_1-A_0)\le|A_0-A_1|$. Since the operators $\sigma^{yz}_{bc}$ are positive and add up to $\rho_R$, and $|A_0+A_1|\ge0$, it follows that
\begin{equation*}
\mathcal B\le1+\langle|A_0+A_1|\rangle+\langle|A_0-A_1|\rangle,
\end{equation*}
where $\langle X\rangle:=\Tr[\rho_RX]$. Finally, $\langle|X|\rangle\le\langle X^2\rangle^{1/2}$ and $\sqrt u+\sqrt v\le\sqrt{2(u+v)}$ give
\begin{equation*}
\begin{split}
\mathcal B&\le1+\sqrt{2\,\big\langle(A_0+A_1)^2+(A_0-A_1)^2\big\rangle}\\
&=1+2\sqrt{\langle A_0^2+A_1^2\rangle}\;\le\;1+2\sqrt2 .
\end{split}
\end{equation*}
In the Bell scenario, with a state $\rho_{ABC}$ and measurements $\{E_{a|x}\}$, $\{B_{b|y}\}$ and $\{C_{c|z}\}$, the same argument applies with Alice's system in place of $R$ and $\sigma^{yz}_{bc}:=\Tr_{BC}[(\mathbb I\otimes B_{b|y}\otimes C_{c|z})\rho_{ABC}]$.

In both cases, the three terms in the first line of Eq.~\eqref{eq:quantbancal} are computed from a single POVM, $\{M^{00}_{bc}\}$ in the game and $\{B_{b|0}\otimes C_{c|0}\}$ in the Bell scenario. In the game, this is because Bob acts with $y=0$ also in the $\chi$ rounds, as in the proof of Theorem~\ref{theorem1}.

\end{proof}

\noindent In the Bell scenario, the value $1+2\sqrt2$ is attained with the GHZ state $(|000\rangle+|111\rangle)/\sqrt2$, Alice measuring $(Z-X)/\sqrt2$ for $x=0$ and $(Z+X)/\sqrt2$ for $x=1$, and Bob and Charlie measuring $Z$ for input $0$ and $X$ for input $1$. With numbers $a_x=\pm1$ in place of the operators $A_x$, the same argument gives $\mathcal B\le1+|a_0+a_1|+|a_0-a_1|=3$, which is Theorem~\ref{theorem1} again. Applied to the Svetlichny inequality, it gives the values $4$ and $4\sqrt2$ quoted in Sec.~\ref{sec:conclusions}. A semidefinite relaxation of the sequential scenario, of the moment-matrix type used in Refs.~\cite{TavakoliCruzeiro2021,Miklin2020}, returns the same bound to within the solver tolerance of $10^{-8}$, an independent numerical check of Proposition~\ref{prop:qbound}.

The optimal strategies have a simple structure. In the strategy above, and also in the GHZ strategy, $C_0=B_0$, so that
\begin{equation}
\begin{split}
\mathcal B={}&1+\langle A_0B_0\rangle+\langle A_1B_0\rangle\\
&+\langle A_1B_1C_1\rangle-\langle A_0B_1C_1\rangle .
\end{split}
\end{equation}
This is $1$ plus the CHSH expression of Alice and the pair $BC$, with $B_0$ and $B_1C_1$ as the two observables of the pair, and the quantum maximum of the CHSH expression is $2\sqrt2$~\cite{Cirelson1980}. In these strategies the quantum advantage is therefore bipartite, across the cut between Alice and the pair $BC$, a point we return to in Sec.~\ref{sec:conclusions}.

\section{Conclusions and future directions}
\label{sec:conclusions}

Our results extend to the tripartite setting the correspondence between Bell scenarios and sequential contextuality scenarios that is familiar in the bipartite case. For each of the Mermin, NS$_2$, T$_2$ and Svetlichny notions of tripartite locality, we identify a corresponding sequential scenario and show that the Bell locality assumption is mapped to assumptions of noncontextuality, which imply the same factorized form of the probabilities at the ontological level. The correspondence is exact except for T$_2$, where the sequential scenario fixes the time ordering of Bob and Charlie in advance (Table~\ref{tab:summary}). In all four cases it relies on preparation noncontextuality for Alice, supplemented by transformation noncontextuality for Bob in the Mermin case and by measurement noncontextuality for Bob and Charlie in the NS$_2$ case. In the Mermin case, transformation noncontextuality cannot be replaced by preparation and measurement noncontextuality, as the GHZ correlations show (Sec.~\ref{sec:seq_ns2}). In this way, the corresponding tripartite nonlocality arguments are recast as proofs of generalized contextuality.

On the applied side, Sec.~\ref{sec:pom_new} extends parity-oblivious multiplexing, a two-party prepare-and-measure task, to a tripartite sequential one, in which Bob acts on the system between Alice's preparation and Charlie's measurement. The score in the resulting game, which is five times the winning probability, is a linear function of the Bell expression in a T$_2$ inequality of Bancal \emph{et al.}~\cite{Bancal2013}. The relation~\eqref{eq:pom_payoff_bridge} maps the T$_2$-local bound $3$, the quantum maximum $1+2\sqrt2$ and the algebraic maximum $5$ of the Bell inequality onto the noncontextual bound $4$, the quantum maximum $3+\sqrt2$ and the algebraic maximum $5$ of the game, in the same way as the success probability of parity-oblivious multiplexing is related to the CHSH expression. As in the bipartite case, where such games underlie semi-device-independent protocols~\cite{Pawlowski2011,RochiCarceller2022}, a violation of the noncontextual bound certifies nonclassicality on the basis of the time ordering of the operations and of Alice's operational equivalence~\eqref{eq:opeqA}, rather than of the spacelike separation of three devices. 

Several questions remain. First, the optimal quantum strategies that we have found are effectively bipartite across the cut $A|BC$. The same happens for the sequential analogue of the Svetlichny inequality. With Alice's operational equivalence~\eqref{eq:opeqA} alone, its noncontextual bound is $4$ and its quantum value is $4\sqrt2$, as in the Bell scenario, and the latter is attained with Bob merely applying an input-dependent unitary and outputting a constant. What would count as genuinely tripartite contextuality in a sequential scenario, where all information flows along a single chain, is therefore an open conceptual question. Second, a sequential scenario that corresponds exactly to T$_2$ would have to leave the order of Bob and Charlie open. A natural candidate is one in which this order is chosen at random after Alice's preparation and the statistics are the same for both orders. The same distribution $\mu(\lambda_{BC})$ and the same response function $\xi_A$ must then serve both orders, as T$_2$ demands. We leave its analysis for future work. Further directions include extending the correspondence to network scenarios~\cite{Tavakoli2022}, which involve independent sources and therefore more than a single sequential chain, and constructing sequential games from other tripartite inequalities~\cite{Faleiro2026}.

\begin{acknowledgments}

S.K.\ and L.C.\ acknowledge support from the ERC Advanced Grant QU-BOSS, GA no. 884676.
L.C.\ also acknowledges funding by national funds through FCT -- Fundação para a Ciência e a Tecnologia, I.P., under the support UID/50014/2025 (\url{https://doi.org/10.54499/UID/50014/2025}).

During the preparation of this work, the authors used Claude (Anthropic; models Claude Opus~5.5 and Claude Fable~5.2) and ChatGPT (OpenAI; models ChatGPT Astra~6.1 and Sol~6.2) as research assistants. They were used to check analytical arguments, to stress-test proofs, to produce the figures, and to edit the language. All suggestions were checked independently by the authors. The authors take full responsibility for the content of this publication.

\end{acknowledgments}

\bibliography{references}

\end{document}